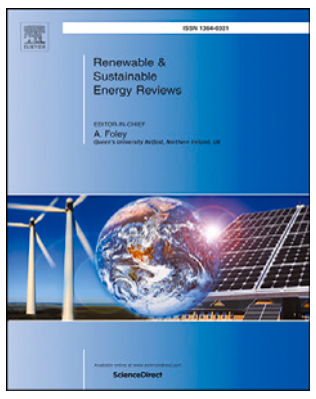

# Physics-informed and safe reinforcement learning for power and energy systems: A critical review[☆]

Eduardo J. Salazar[a,*], Josh Eichman[a], Mario Martín[b], Mauro Jurado[c], Ali Agga[d], Dimitrios Lagos[a], Maite Etxandi-Santolaya[a], Khaled Laadjal[e]

[a] *Energy Systems Analytics Group, Catalonia Institute for Energy Research (IREC), Carrer Jardins de Les Dones de Negre, 1, 2a Planta, Sant Adrià de Besòs, Barcelona, 08930, Spain*
[b] *Knowledge Engineering and Machine Learning Group, Department of Computer Science, Universitat Politècnica de Catalunya–BarcelonaTech, Carrer Jordi Girona, 1–3, Campus Nord, Barcelona, 08034, Spain*
[c] *Instituto de Energía Eléctrica, Universidad Nacional de San Juan (UNSJ), Av. Libertador General San Martín (Oeste) 1109, San Juan, 5400, Argentina*
[d] *Artificial Intelligence Department, IMDEA Energy Institute, Avda. Ramón de la Sagra, 3, Parque Tecnológico de Móstoles, Móstoles, Madrid, 28935, Spain*
[e] *Power Systems Group, Catalonia Institute for Energy Research (IREC), Carrer Jardins de Les Dones de Negre, 1, 2a Planta, Sant Adrià de Besòs, Barcelona, 08930, Spain*

## HIGHLIGHTS

- Physics-informed RL improves learning but does not by itself guarantee safety.
- Hybrid learning-and-guard architectures provide a clear, auditable design pattern.
- Voltage control, OPF, microgrids and multi-energy systems lead the current evidence.
- Model validity, transfer and deployment evidence remain the main barriers.
- A staged roadmap links safety, validation and lifecycle sustainability.

## ARTICLE INFO

*Keywords:*
Physics-informed reinforcement learning
Safe reinforcement learning
Constrained reinforcement learning
Power and energy systems
Digital twins
Smart grids

## ABSTRACT

Reinforcement learning (RL) is a machine-learning approach to sequential decision-making in which an agent improves its control policy through interaction with a dynamic environment. This capability is attractive for power and energy systems, where renewable integration, distributed energy resources, storage, electric vehicles, flexible demand, and sector coupling create high-dimensional, time-dependent decision problems that are difficult to prescribe in advance. Conventional RL, however, does not inherently encode governing physics or enforce stability, thermal, device, comfort, and degradation constraints. Physics-informed RL and safe RL address this limitation by incorporating domain knowledge through structured observations, reward and cost terms, model-based rollouts, graph-based representations, structured policy architectures, constrained optimization, safety layers, and formal certificates.

This critical review examines 142 core studies and eight contextual comparators across power-system operation, optimal power flow and dispatch, microgrids and multi-energy systems, electric mobility and storage, buildings, and demand-side flexibility. Hybrid architectures provide the most transparent allocation of functions: physical models and priors support representation, sample efficiency, and structured generalization within their stated validity regions, while a separate constraint-handling mechanism restricts the actions applied to the system. The principal unresolved issues are model-validity specification, transfer across networks and operating regimes, comparability of safety claims, reproducibility, lifecycle effects, and the lack of hardware and field validation. The review derives design criteria for architecture selection and a sequence of validation steps for deployment.

[☆] This article is part of a special issue entitled: “AI for Energy Systems” published in Renewable and Sustainable Energy Reviews.

[*] Corresponding author.
*Email address:* ejsalazar@irec.cat (E.J. Salazar).

## Nomenclature

### *Abbreviations and model names*

- AC/DC Alternating/direct current
- AGC Automatic generation control
- AI/ML Artificial intelligence/machine learning
- ARO Adaptive robust optimization
- BESS Battery energy storage system
- BNN/GNN/NN Bayesian neural network/graph neural network/neural network
- CBF Control barrier function
- CHP Combined heat and power
- CMDP Constrained Markov decision process
- CPO/PPO Constrained/proximal policy optimization
- DDPG/TD3 Deep deterministic policy gradient/twin delayed DDPG
- DER/DG Distributed energy resource/distributed generator
- DistFlow/LinDistFlow Distribution branch-flow formulation/its linearized form
- DR/DRL Demand response/deep reinforcement learning
- ECM/P2D/SPM Equivalent circuit model/pseudo-two-dimensional electrochemical model/single-particle model
- EMS/HEMS Energy/home energy management system
- ES/RES Energy storage/renewable energy source
- EV/HEV/EVSE Electric vehicle/hybrid electric vehicle/electric vehicle supply equipment
- FACTS Flexible alternating-current transmission system
- FEC/OCV Full equivalent cycles/open-circuit voltage
- HIL Hardware-in-the-loop
- HVAC Heating, ventilation and air conditioning
- IES Integrated energy system
- IT/SLA Information technology/service-level agreement
- KKT Karush–Kuhn–Tucker
- MDP/MPC Markov decision process/model predictive control
- OCPP/OLTC Open Charge Point Protocol/on-load tap changer
- OPF/SCOPF/DCOPF Optimal power flow/security-constrained OPF/direct-current OPF formulation
- ORC Organic Rankine cycle
- P2P Peer-to-peer
- PF Power flow
- PINN/PIRL Physics-informed neural network/physics-informed reinforcement learning
- POD/ROCOF Power oscillation damping/rate of change of frequency
- PV Photovoltaic
- RL/SARSA Reinforcement learning/state–action–reward–state–action learning
- SoC/SoE/SoH State of charge/energy/health
- V2G/V2X Vehicle-to-grid/vehicle-to-everything
- VAR Volt-ampere reactive; reactive-power quantity in Volt–VAR control
- VPP Virtual power plant
- V1–V5 Validation levels defined in Section 2
- $N-1$ Single-component-outage contingency criterion

### *Learning, optimization and assurance notation*

- $t$, $\Delta t$; $T$, $H$ Time index or time, time step; decision or forecast horizon. Temperature and torque uses of $T$ are listed below.
- $s_t$, $a_t$, $r_t$, $\mathbf{c}_t$ State, action, reward and constraint-cost signals at time $t$
- $p(s_{t+1} \mid s_t, a_t)$ State-transition kernel; distinct from dispatch vector $p$ below
- $\pi$, $\pi_\theta$; $\theta$ ($\vartheta$), $\phi$ Policy; policy parameters (including the alternate glyph $\vartheta$) and critic parameters
- $Q$, $Q_\phi$, $Q_r$, $Q_c$ Action-value function/critic and reward/cost critics; Q in the algorithm legend denotes Q-learning. Distinct from reactive power and heat.
- $\gamma$, $\mathbb{E}_\pi$ Discount factor and expectation under policy $\pi$
- $J(\pi)$, $J_r(\pi)$ Expected discounted return and reward objective
- $c_j$, $J_{c_j}$, $d_j$; $j$, $m$ Constraint cost, expected cumulative cost and its bound; constraint index and number of constraints
- $h(s,a)$, $g(s,a)$ Equality- and inequality-constraint functions; not the barrier function $h(x)$ below
- $a_{\text{RL}}$, $a_{\text{raw}}$, $a_t^{\text{raw}}$ Candidate action proposed before feasibility correction
- $a_{\text{safe}}$, $a_t^{\text{safe}}$; $u_{\text{raw}}$, $u^*$ Corrected action; raw and corrected physical control inputs
- $a^*$ Expert action in a state–action demonstration pair
- $\mathcal{A}_{\text{safe}}$, $\mathcal{A}_{\text{feas}}$, $\mathcal{U}_{\text{safe}}$ Modeled safe/feasible action sets and safe control-input set
- $\Pi_{\mathcal{A}}$, $W$, $\|\cdot\|_W$ Projection onto the indicated set, weighting matrix and corresponding weighted norm
- $x$, $u$; $\mathcal{C}_{\text{safe}}$, $h(x)$ Physical-system state and input; safe state set and barrier function
- $V(x)$, $\dot{V}(x,u)$, $\alpha$ Lyapunov function, its time derivative and decay parameter; $\alpha$ also appears in the discrete barrier condition
- $\mathcal{L}$, $\mathcal{L}_{\text{RL}}$, $\mathcal{L}_{\text{constraint}}$ Total learning loss, RL loss and constraint penalty
- $\lambda_c$, $\lambda_p$, $\lambda_{\text{phys}}$ Constraint and physics-residual regularization weights
- $\mathcal{F}_{\text{phys}}$, $\hat{s}'$, $\hat{s}_{t+1}$; $\hat{f}$, $\hat{f}_{\text{phys}}$ Physical residual, predicted successor state and predictive transition models
- $z_t$, $f_{\text{GNN}}$ Graph-encoded representation and graph-encoder map
- $o$, $\nu(s)$ Perturbed observation and adversarial observation map
- $c^\top p$ Linear dispatch objective: cost-coefficient vector $c$ and dispatch vector $p$
- $P$, newP (projection inset) Schematic of candidate and projected points in the OPF-loop inset; distinct from active power $P$
- $n$ Number of studies in the indicated category or group

### *Network and dynamic-control quantities*

- $P$, $P_i$, $P_{ij}$; $Q$, $Q_i$, $Q_{ij}$ Active and reactive electrical power; subscripts denote a device/bus or branch
- $V$, $V_i$, $I$, $I_{ij}$ Electrical voltage and current; local or branch quantities as indicated
- $S_{ij}$, $S_{ij}^{\max}$; $S_{\text{tr}}$ Branch apparent power and its limit; transformer apparent-power loading
- $z_{ij}$, $r_{ij}$, $x_{ij}$; $Y$ Branch impedance, resistance and reactance; network admittance matrix
- $i$, $j$; $N$, $N_c$ Bus/device or branch-end indices; number of buses and controllable agents. In $r_{ij} + jx_{ij}$, $j$ is the imaginary unit.
- $\mathcal{G} = (\mathcal{V}, \mathcal{E})$ Network graph with vertex set $\mathcal{V}$ and edge set $\mathcal{E}$
- $f$, $f_0$, $\Delta f$; $df/dt$ Grid frequency, reference frequency, frequency deviation and ROCOF
- $\delta_i$, $\Delta\delta_{ij}$ Rotor angle and relative rotor-angle difference
- $P_m$, $P_e$, $\Delta P$ Mechanical power, electrical power and the imbalance $P_m - P_e$
- $\text{tap}_t$, $\mathcal{T}$, $\Delta\text{tap}$; $c_i$ OLTC tap, allowed tap set and tap change; binary capacitor-switching command
- $P_i^*$, $Q_i^*$; $P_i^{\text{curt}}$, $P_i^{\text{PV}}$ Active/reactive setpoints; curtailed and available PV power
- $P_0$, $Q_0$, $K_f$, $K_v$, $\Delta V$ Reference powers, active-power/frequency and reactive-power/voltage droop gains, and voltage deviation
- $\zeta$, $\eta_{\text{stab}}$ Damping ratio and indicated transient-stability margin; the figure does not define the margin’s normalization
- $\Delta P_{\text{inv}}$, $\Delta P_m$, $\Delta P_{\text{shed}}$ Inverter support, generator modulation and load-shedding power changes
- $u_{\text{POD}}$, $\Delta u_{\text{damp}}$ Damping-control signal and oscillation-control adjustment
- $\min$, $\max$, $0$, $*$ Quantity-specific lower/upper bound, reference value and commanded setpoint; an asterisk denotes an expert action in the demonstration buffer

### *Multi-energy, storage and vehicle quantities*

- $E_t$, $E^{\min}$, $E^{\max}$ Stored energy and its lower and upper limits

$P_t^{\text{ch}}$, $P_t^{\text{dis}}$, $\eta^{\text{ch}}$, $\eta^{\text{dis}}$ Charging/discharging power and corresponding efficiencies

$P_t$, $Q_t$ (heat balance); $F_t^{\text{gas}}$, $H_t$ Electrical power, thermal power/heat-flow quantity, gas flow and hydrogen quantity in the multi-energy diagram; physical bases are model-specific

$T_t$, $\lambda_t$, $\hat{w}_{t:t+H}$ Temperature, market-price signal and forecasts over the horizon $H$

$u_t^{\text{CHP}}$, $u_t^{\text{switch}}$, $P_t^{\text{DR}}$ CHP control command, switching command and demand-response power

gen, load, $\text{grid}, \text{in/out}$, loss Generation, demand, grid import/export and losses in balance-equation labels

$\text{ch/dis}$, th, EL, $H_2$ Charge/discharge, thermal storage, electrolyzer and hydrogen labels; CHP, BESS, boiler and gas labels identify the corresponding assets/carriers

$P_{\text{grid}}$, $P_{\text{load}}$, $P_{\text{RES}}$, $P_{\text{bat}}$ Grid, load, renewable-source and battery power in the illustrated grid balance

$P_{\text{dem}}$, $F$, $v$ Vehicle power demand, tractive force and speed

$T$ (vehicle); $T$ (battery) Torque in the vehicle limit; temperature in the battery limits and degradation model

$R$, $\text{OCV(SoC)}$ Internal resistance and SoC-dependent open-circuit voltage in the illustrated equivalent-circuit relation

$f(t, \text{FEC}, I, T, \text{SoC})$ Illustrated battery-degradation relationship; distinct from the grid frequency $f$

$X$; $\Delta\text{SoH}$ Generic bounded battery variable (SoC, $V$, $I$, $T$ or $P$); change in state of health

$t_{\text{dep}}$, $\text{SoC}_{\text{req}}$ Departure time and required departure state of charge

$P_{\text{EVSE}}$, $\eta$; chg, dch Charger power and conversion efficiency; charging/discharging bound labels

## 1. Introduction

The transition toward low-carbon, distributed, and increasingly electrified power and energy systems is changing both their physical architecture and the nature of their control problems. Large centralized plants increasingly coexist with weather-dependent generation, inverter-based resources, distributed storage, electric vehicles (EVs), flexible buildings, data centers, and multi-energy infrastructures. These assets create valuable flexibility, but they also introduce uncertainty, nonlinear interactions, discrete and continuous decisions, communication dependencies, and competing economic and environmental objectives. Intelligent control must therefore do more than minimize operating cost: it must maintain power balance and voltage/frequency security; respect converter, network, state-of-charge (SoC), and state-of-health (SoH) limits; preserve thermal comfort and service quality; and support resilience under changing operating conditions.

Reinforcement learning (RL) provides a natural framework for such sequential decisions. An RL agent observes the environment, selects an action, receives a reward, and progressively learns a policy that associates system states with control decisions. Modern deep RL combines the Bellman principle of optimality, temporal-difference learning, and function approximation, allowing policies to operate in continuous and high-dimensional state and action spaces. This adaptability has led to applications in demand response, voltage and frequency regulation, economic dispatch, microgrid energy management, heating, ventilation and air conditioning (HVAC), storage, and EV coordination [1–7].

The same flexibility that makes RL attractive also makes its deployment difficult. Trial-and-error exploration can produce unsafe actions; neural approximations can extrapolate poorly outside the training distribution; a scalar reward can hide rare but severe violations; and a policy trained in simulation can deteriorate when topology, forecasts, equipment parameters, communication delays, or market rules change. In energy infrastructure, these errors can produce voltage excursions, thermal overloads, unstable frequency trajectories, comfort violations, premature asset aging, or infeasible dispatch schedules.

These limitations have encouraged the development of physics-informed reinforcement learning (PIRL), safe RL, constrained RL, and model-based or digital-twin-assisted RL. The approaches are related but not equivalent. Explicit PIRL embeds physical structure inside the learning process through states, residual losses, transition models, actor or critic parameterizations, graph representations, or differentiable simulators. Safe and constrained RL instead focus on the decision applied to the system, using feasible-action sets, projection, shielding, Lyapunov or barrier conditions, constrained Markov decision processes (CMDPs), chance constraints, model predictive safety filters, or embedded optimization [8,9]. Physics-informed learning can improve data efficiency and interpretability and may support structured generalization within the modeled validity region, but it does not automatically guarantee safety. Conversely, a safety layer can enforce modeled limits without improving the internal representation learned by the agent. Hybrid designs can therefore combine these roles while keeping their assumptions auditable.

Despite rapid growth, the literature remains fragmented. Similar mechanisms appear under different labels, while papers using the same label may provide very different levels of physical integration and operational assurance. A reward penalty, a graph neural network, an alternating-current (AC) power-flow layer, and a control barrier function are all described as physics-aware in parts of the literature, yet they affect the control loop in fundamentally different ways. Validation is equally heterogeneous: performance on a standard feeder, high-fidelity co-simulation, hardware-in-the-loop (HIL), and closed-loop field operation do not support the same claim.

This review examines how physical knowledge enters the learning process, how it affects control decisions, and what confidence is supported by the reported validation. The 150 full-text studies are compared by the physical information used, its point of insertion in the RL pipeline, the mechanism used to preserve feasibility, and the validation level. This comparison separates learning-oriented uses of physics from explicit constraint enforcement, identifies architectures that combine both functions, and records whether the evidence extends beyond standard simulation. It also establishes criteria for comparing safety and physics-integration claims across applications.

### *1.1. Position relative to prior reviews*

The literature relevant to physics-informed and safe RL has developed through several partially connected review streams. Reviews of RL for demand response and energy management established useful classifications based on algorithms, agent structures, objectives, electricity prices, renewable integration, and the flexibility being controlled [1]. Building-energy reviews similarly examine how physical knowledge can be supplied through inputs, outputs, architectural constraints, hybrid models, and physics-based regularization [10]. These works provide important organizational foundations, but they generally emphasize application categories, algorithm choice, or predictive performance.

A second stream covers RL across power and sustainable energy systems, including voltage and frequency control, dispatch, microgrids, buildings, storage, and EVs [2–6]. These reviews demonstrate the breadth of RL-based control, but physical information is often treated implicitly as part of the environment, reward, or simulator. General PIRL reviews provide a more explicit account of how governing knowledge can enter states, objectives, transition models, and neural architectures [11]; however, their cross-domain scope leaves less room for energy-specific questions such as AC feasibility, stability margins, converter limits, battery degradation, thermal comfort, and sector coupling.

**Table 1**
Positioning against representative review streams.

| Review stream | Typical coverage | Focus of this review |
| --- | --- | --- |
| RL for demand response and energy management | Algorithms, energy systems, agent structures, objectives, renewable integration, and price modeling [1]. | Examines how network, flexibility, comfort, and storage constraints enter sequential decisions and how their enforcement is validated. |
| Physics-informed ML for buildings | Physics-informed inputs, outputs, architectures, losses, and hybrid models for building-energy modeling [10]. | Extends the physics-integration perspective from prediction to sequential control across grids, storage, markets, and sector-coupled systems. |
| General RL for power and sustainable energy | Broad applications in control, scheduling, HVAC, EVs, storage, and sustainable-energy operation [2–6]. | Separates the physical prior from the mechanism used to learn, enforce, or validate it. |
| General PIRL | Cross-domain taxonomies of physics integration within RL pipelines [11]. | Assesses physical feasibility, operational safety, model validity, and deployment evidence in energy applications. |
| Safe RL for power systems | Safety layers, constrained formulations, shielding, and integrated optimization for frequency, voltage, and energy management [12]. | Adds explicit PIRL, model-based and digital-twin-assisted RL, degradation-aware control, buildings, EV-grid interaction, and multi-energy systems. |
| DRL for resilience | Emergency operation, restoration, recovery, cyber-physical resilience, and uncertainty [13]. | Compares resilience methods by physical prior, constraint handling, safety mechanism, and validation evidence. |

Safe RL reviews for power systems address part of this gap through safety layers, constrained formulations, shielding, and optimization-based correction [12]. Resilience-oriented reviews provide a complementary perspective on restoration, emergency operation, cyber-physical disturbances, uncertainty, and recovery [13]. Nevertheless, physics integration, safety assurance, model-based learning, resilience, and validation are often discussed as separate topics.

Studies are compared by four attributes: the physical prior, its point of insertion in the RL pipeline, the mechanism used to prevent or correct unsafe decisions, and the supporting validation evidence. These attributes distinguish methods that use similar terminology but provide different forms of assurance. Table 1 compares this scope with the principal review streams.

### *1.2. Research questions and scope*

The review examines RL-based sequential decision-making in power and energy systems where physical or operational knowledge affects learning, prediction, policy structure, action selection, or constraint handling. It asks how this knowledge enters the control loop, what learning or safety benefit it provides, and what validation supports its use.

The core evidence includes physics-informed, constrained, safe, and model-based approaches when the role of physical or operational knowledge is identifiable. A generic economic reward alone does not establish physics integration, and a physical simulator used only for evaluation is insufficient. Section 2 gives the selection criteria.

Market participation, transport energy management, buildings, data centers, and industrial processes fall within the scope when the decisions concern energy conversion, storage, network operation, thermal service, or device constraints. Contextual comparators are identified separately from the core studies.

## 2. Review design and analytical framework

### *2.1. Literature identification and study selection*

This critical review uses structured literature identification and study-level coding to compare physics-integration mechanisms, safety claims, and validation evidence across power and energy applications.

The review was designed to capture both studies explicitly identified as physics-informed reinforcement learning and related approaches in which physical or operational knowledge modifies learning or constrains the resulting decision. Structured searches of IEEE Xplore and ScienceDirect were complemented by searches of Google Scholar and arXiv, backward reference tracing, and forward citation searches. The searches were last updated in July 2026.

Three concept blocks guided the search: RL formulations, electrical and energy-system applications, and physical or safety information. The first included terms such as *physics-informed RL*, *safe RL*, *constrained RL*, *shielding*, *safety layer*, *Lyapunov RL*, *control barrier function*, *model-based RL*, and *digital-twin-assisted RL*. The second covered power systems, distribution networks, microgrids, optimal power flow (OPF), dispatch, voltage and frequency control, storage, EVs, buildings, demand response, data centers, and multi-energy systems. The third included power-flow equations, topology, stability conditions, operating limits, degradation, thermal dynamics, comfort constraints, and resilience. Table 2 summarizes the search blocks, eligibility boundaries, and coding logic.

Each candidate study underwent an individual full-text assessment. For every paper, bibliographic, methodological, application, physics-integration, safety, and validation attributes were extracted into a structured state-of-the-art matrix. This matrix provided the basis for systematic categorization and cross-study comparison; consolidation was performed only after the individual assessments, by reconciling overlapping records and related publication versions. When preprint, conference, and journal versions reported substantially overlapping methods and experiments, the most complete peer-reviewed version was retained. Eligibility required RL to address a sequential decision problem in an electrical or energy system and physical knowledge to affect the formulation, learning process, action selection, constraint handling, model coupling, architecture, or safety assessment. A physical simulator used only for evaluation was not sufficient for inclusion. Pure forecasting, optimization without RL, generic non-energy scheduling, and cyber-only decision problems were outside the scope. The assembled full-text set comprises 142 core evidence records and eight contextual energy-RL comparators retained to anchor application-specific baselines, for a total of 150 studies. The contextual records were not treated as independent evidence of physics integration or safety assurance.

**Table 2**
Search concepts, eligibility boundaries, and analytical coding.

| Element | Terms or analytical logic |
| --- | --- |
| Information sources | IEEE Xplore and ScienceDirect; supplementary Google Scholar and arXiv searches; backward and forward citation tracing. |
| Learning and control | physics-informed, physics-aware, model-informed, safe, constrained, shielded, Lyapunov, barrier-function, chance/risk-constrained, model-based, digital-twin-assisted, and hybrid knowledge–data RL. |
| Energy applications | power systems, distribution networks, microgrids, optimal power flow, security-constrained optimal power flow, dispatch, voltage and frequency control, inverters, electric vehicles, vehicle-to-grid operation, batteries, buildings, demand response, energy hubs, and electricity–gas–heat–hydrogen systems. |
| Physical and safety information | AC/DC power flow, DistFlow/LinDistFlow, topology, feasibility, stability, SoC/SoH, degradation, thermal comfort, equipment limits, resilience, and renewable uncertainty. |
| Eligibility boundary | RL had to address sequential energy-system control and physical knowledge had to affect formulation, learning, action selection, constraint handling, architecture, model coupling, or safety assessment. A physical simulator used only for evaluation was insufficient. |
| Analytical unit | Study-level coding by domain, physical prior, injection point, safety mechanism, RL family, validation maturity, reported evidence, principal finding, and unresolved limitation. |

The eight contextual comparators cover frequency and automatic-generation control [14–16], transient-security dispatch [17], networked-microgrid operation [18], inverse-RL storage bidding [19], and home-energy scheduling or residential demand response [20,21]. Descriptive counts cover all 150 studies included in the review, while the synthesis of physics integration and safety mechanisms draws on the 142 core studies.

**Literature sources**
IEEE Xplore and ScienceDirect; Google Scholar, arXiv, and citation tracing
Last search update: July 2026

⇓

**Publications considered for inclusion: 157**
Assessment against the inclusion criteria

⇓

**Publications not included: 7**
Four scope exclusions: cyberdefense, EV routing/logistics, quantum-battery control, and non-energy manufacturing scheduling.
Three conference papers superseded by journal versions.

⇓

**Studies included in the review: 150**
**142 core studies + 8 contextual comparators**

**Fig. 1.** Selection of studies included in the review.

The review considered 157 publications for inclusion: 150 were included, four were outside the scope, and three conference papers were superseded by journal versions. Fig. 1 summarizes the selection of the reviewed studies.

### *2.2. Coding framework and validation maturity*

Each study was coded by application domain, physical prior, point of physics injection, safety mechanism, RL family, validation maturity, and reported evidence. Physics could enter through state construction, reward or cost design, action projection, constrained optimization, actor or critic architecture, graph representation, model-based rollout, digital twin, or formal certificate. One primary domain and one primary injection mechanism were used for corpus-level comparison, while secondary labels retained cross-domain and hybrid characteristics. Fig. 2 links these dimensions at the system level.

Validation evidence was classified into five levels: V1, conceptual or proof-of-concept simulation; V2, standard benchmark simulation; V3, high-fidelity simulation or co-simulation, digital twins, operational-data replay, or large-scale real-time simulation; V4, controller-HIL, power-HIL, or laboratory hardware; and V5, controlled field trials or live operational validation. The scale separates algorithmic performance from the strength of evidence supporting deployment claims. Operational-data replay refers to policy evaluation using recorded or reconstructed operating trajectories. Measured inputs, system size, or short inference times alone do not establish a higher validation level. Of the 150 studies, four (2.7%) were classified as V1, 127 (84.7%) as V2, 16 (10.7%) as V3, two (1.3%) as V4, and one (0.7%) as V5.

### *2.3. Critical synthesis*

Because the studies report different systems, objectives, models, and performance metrics, the analysis compares mechanisms rather than pooled effects. Comparison variables include the validity of the physical prior, the location and strength of constraint enforcement, robustness to uncertainty and model mismatch, transfer across systems and operating regimes, computational feasibility, asset-health effects, reproducibility, and validation evidence. Tables 3 and 4 organize this comparison by thematic group and application domain.

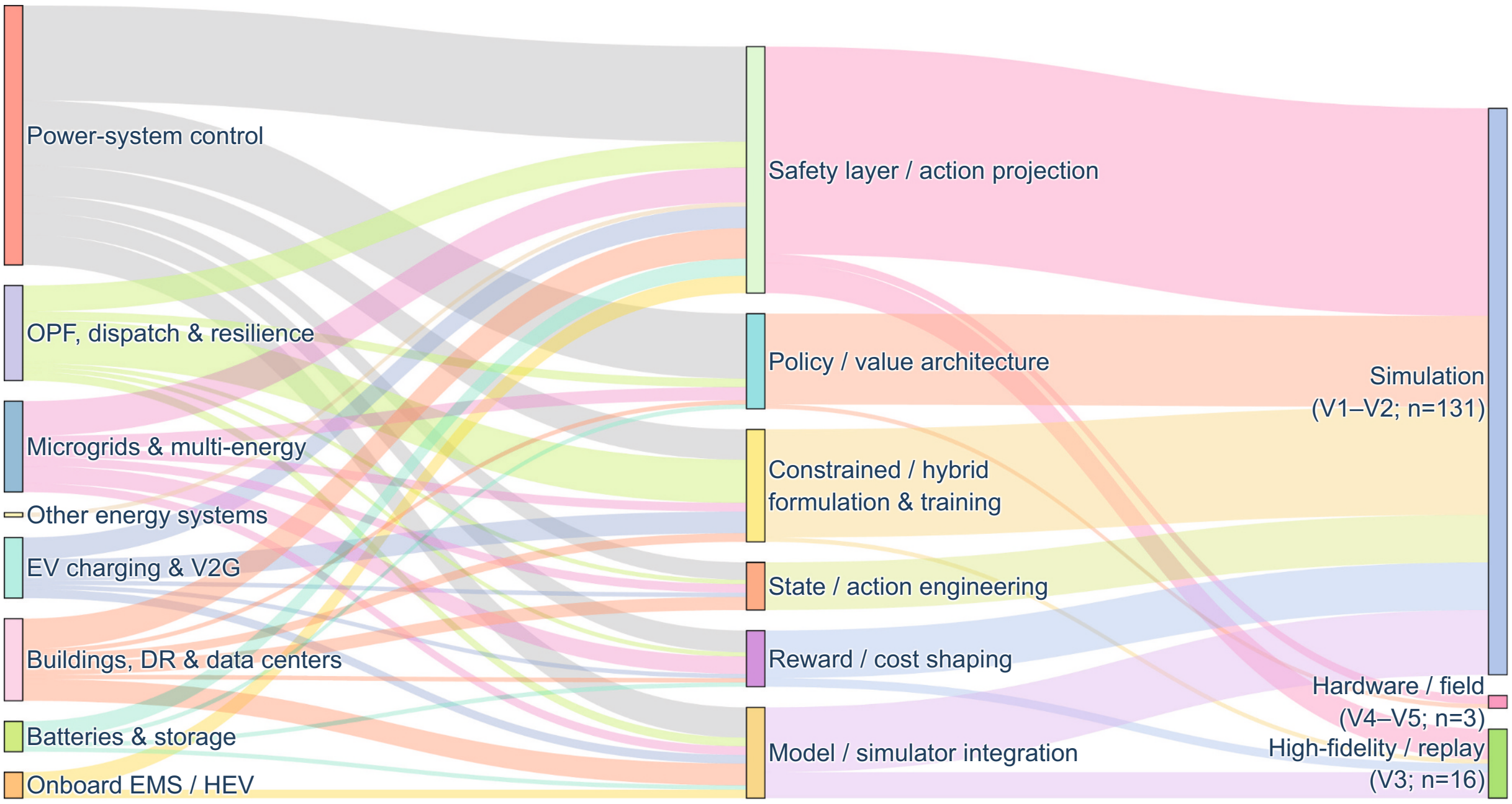

**Fig. 2.** Sankey view of the reviewed studies linking application domains, physics-integration mechanisms, and validation maturity. Link widths are proportional to the number of studies in each transition. Each study is classified by its main domain and physics-integration mechanism. Validation is grouped as V1–V2 (131 studies), V3 (16), and V4–V5 (3).

**Table 3**
Correspondence between the 14 primary thematic clusters and the five narrative domains.

| Narrative domain | Thematic clusters covered |
| --- | --- |
| Power-system operation, voltage and stability Section 4.1 | Voltage, Volt–VAR and inverter control; frequency, transient stability and emergency control; distribution-network operation, reconfiguration and preventive control. |
| OPF, dispatch, markets and restoration Section 4.2 | OPF, SCOPF and real-time dispatch; market, P2P/VPP and low-carbon dispatch; restoration, resilience and extreme-event operation. Market participation is discussed here when the primary decision concerns bidding, trading or economic dispatch, even if the resource is a microgrid or battery. |
| Microgrids and multi-energy systems Section 4.3 | Microgrid control and energy management; multi-energy systems, energy hubs and networked microgrids. |
| EVs, batteries and transport energy management Section 4.4 | EV charging, V2G and aggregator services; onboard vehicle EMS and hybrid storage; batteries, storage markets and degradation-aware control. The ship energy-management and cruise-ship hotel-system studies from the mixed industrial/transport cluster are discussed here [22,23]. |
| Buildings, demand-side flexibility and industrial energy systems Section 4.5 | Buildings, HVAC and district cooling; demand response, HEMS and flexible loads. The data-center studies [24–26] and organic Rankine cycle study [27] from the mixed industrial/transport cluster are discussed here because they address energy management for computing facilities or thermal-process operation. |

## 3. Conceptual foundations: where physics enters RL

A conventional RL problem is commonly described as a Markov decision process with state $s_t$, action $a_t$, reward $r_t$, transition kernel $p\left(s_{t+1} \mid s_t, a_t\right)$, discount factor $\gamma$, and policy $\pi\left(a_t \mid s_t\right)$. The policy is optimized to maximize

$$J(\pi) = \mathbb{E}_{\pi}\left[\sum_{t=0}^{T} \gamma^t r(s_t, a_t)\right]. \tag{1}$$

In energy systems, this unconstrained form is incomplete. Feasible operation is usually described by equality constraints $h\left(s_t, a_t\right) = 0$ and inequality constraints $g\left(s_t, a_t\right) \leq 0$, where $h$ may represent power balance or thermal dynamics and $g$ may represent voltage limits, line limits, ramping limits, comfort envelopes, or SoC bounds. A constrained formulation can be written as

$$\max_{\pi} J_r(\pi) \quad \text{s.t.} \quad J_{c_j}(\pi) \leq d_j, \qquad j = 1, \ldots, m, \tag{2}$$

where $J_{c_j}$ is the expected cumulative cost associated with constraint $j$. In an actor–critic implementation, the actor proposes control actions, a reward critic estimates long-run performance, and one or more cost critics estimate expected cumulative constraint cost. Lagrangian, primal–dual, or trust-region updates then modify the actor using both performance and safety information. Such an expectation constraint is distinct from an instantaneous operating limit; it can reduce cumulative exposure without guaranteeing that every action is feasible. Chance constraints provide a probabilistic statement, whereas invariance or formal certificate claims require additional assumptions and proofs.

A second family of methods keeps the learned policy but corrects the action before it reaches the physical system:

$$a_{\text{safe}} = \arg\min_a \|a - a_{\text{RL}}\|_W^2 \quad \text{s.t.} \quad h(s, a) = 0, \; g(s, a) \leq 0. \tag{3}$$

This projection pattern is common in voltage control, EV charging, battery scheduling, OPF, and microgrid energy management. It is operationally interpretable because the policy proposes an action and the physical layer enforces the modeled feasible set. Its guarantee is conditional on that model: a projection based on linearized DistFlow, for example, is not automatically an AC-feasibility certificate under severe stress. Even under the stated model, the projection can be infeasible or nonunique and does not establish recursive feasibility unless that property is proved for the closed loop.

A third family embeds physics into learning itself through residuals, model rollouts or architecture. A generic physics-regularized objective can be represented as

$$\mathcal{L} = \mathcal{L}_{\text{RL}} + \lambda_c \mathcal{L}_{\text{constraint}} + \lambda_p \left\| \mathcal{F}_{\text{phys}}(s, a, \hat{s}') \right\|^2, \tag{4}$$

where $\mathcal{F}_{\text{phys}}$ may encode a power-flow, thermal, dynamic, or degradation residual. Explicit PIRL can regularize the actor, critic, transition model, or several components simultaneously. A world model predicts state transitions and supports imagined rollouts; a digital twin also couples a physical or hybrid model with asset or operational data for calibration, state estimation, or lifecycle monitoring. Model drift denotes the loss of agreement between this model and the evolving physical system as equipment, data, firmware, or operating regimes change.

Fig. 3 summarizes these injection points. Physics may enter through observations, reward and cost signals, residual losses, graph-based or structured policy architectures, model rollouts, explicit operating constraints, or a safety filter between the policy and the plant. These locations should be reported separately because they imply different benefits, failure modes, and validation requirements [10,11].

## 4. Literature synthesis by application domain

The 14 thematic clusters classify the 150 studies in detail; the five subsections in Section 4 group them for discussion (Table 3). Studies discussed in more than one domain retain one primary cluster assignment. The mixed industrial and transport cluster is discussed in the transport and demand-side subsections according to the application.

The 150 studies are organized into 14 primary thematic clusters in Table 4. Cluster sizes are: voltage and inverter control, $n = 25$; frequency and stability, $n = 22$; distribution operation, $n = 13$; OPF and dispatch, $n = 10$; markets, $n = 7$; restoration, $n = 5$; microgrids, $n = 7$; multi-energy systems, $n = 12$; EV charging, $n = 14$; onboard energy management, $n = 6$; batteries, $n = 7$; buildings, $n = 6$; demand response, $n = 10$; and other industrial or transport applications, $n = 6$. The table reports the contribution, evidence, and remaining limitations of each family, with grouped citations for study-level traceability. Subsequent sections compare action projection, constrained actor–critic learning, graph priors, Lyapunov or barrier certificates, and model-based rollouts across domains. Application frequency and validation level are reported separately.

Each domain is examined in terms of the physical quantity represented, its point of insertion in the learning loop, its role in learning or feasibility enforcement, and the validation evidence. The domain sections then identify task-specific limitations and research requirements.

### *4.1. Power-system operation, voltage control and stability*

Power-system operation provides a well-developed testbed for physics-informed and safe RL because network equations, measurable security limits, and controllable devices make the relationship between learning and feasibility explicit. This domain brings together three related thematic clusters from Table 3: voltage and inverter control; frequency, transient stability and emergency control; and distribution-network operation, reconfiguration and preventive control. Voltage and Volt–VAR control illustrate this particularly well. DistFlow-based safeguards constrain voltage magnitude [28]; explicit inverter safety layers correct candidate actions [29]; model-augmented methods reduce unsafe exploration [49]; and augmented-Lagrangian formulations move constraint handling into policy optimization [52]. The methods are

**Table 4**
Thematic synthesis and traceability of the reviewed literature. The grouped citations identify all 150 studies included in the review. References [14–21] are contextual comparators and do not independently support the physics-integration or safety claims summarized in each row.

| Thematic cluster | Characteristic physical and learning design | Where the evidence is strongest | Main unresolved challenge | Studies |
| --- | --- | --- | --- | --- |
| Voltage, Volt–VAR and inverter control | Distribution power-flow equations, voltage limits, inverter capability curves and feeder topology enter through projection, explicit safety layers, graph/federated multi-agent architectures, model augmentation and constrained policy updates. | Standard feeders provide repeatable tests of voltage compliance, reactive-power coordination and real-time inference. Projection-based designs make the applied action easier to audit than reward-only approaches. | Linearized-model validity under stressed conditions, transfer to unseen or unbalanced feeders, communication failures and hardware-scale validation remain insufficiently demonstrated. | [28–52] |
| Frequency, transient stability and emergency control | Swing and frequency dynamics, stability margins, voltage-recovery criteria and emergency limits are represented through Lyapunov regularization, barrier filters, risk constraints, certified policies, AGC coordination and safe load shedding. | Dynamic simulations report improved recovery and fewer unsafe trajectories for certificate- or constraint-aware learning relative to unconstrained policies. | Certificates remain difficult to scale to large inverter-dominated AC systems, hybrid actions and uncertain models; HIL and field evidence are still limited. | [14–16,53–71] |
| Distribution-network operation, reconfiguration and preventive control | Topology, DER limits, forecasts and security constraints are coupled with model-based RL, graph surrogates, safe reconfiguration, trust-aware control and preventive or corrective filters. | Learning can accelerate recurring switching and scheduling decisions while preserving a conventional model or feasibility check for the network constraints. | Topology transfer, discrete–continuous coordination, model mismatch, latency and online validation under changing configurations are unresolved. | [72–84] |
| OPF, SCOPF and real-time dispatch | AC/DC power flow, temporal coupling, ramping, storage states, contingencies and transient-security limits enter through physics-informed actors, CMDPs, safety layers, KKT-informed gradients, model rollouts and chance constraints. | Hybrid learning–optimization reduces repeated solution effort and can preserve the role of established OPF or security models. | Large-scale AC generalization, out-of-distribution conditions, transparent computational guarantees and consistent comparison with optimized baselines require stronger evidence. | [17,85–93] |
| Market, P2P/VPP and low-carbon dispatch | Network limits, market-clearing logic, dynamic operating envelopes, bidding rules and carbon objectives are combined with safe multi-agent, adversarial, model-based and hybrid learning. | Reported applications include coordinated bidding, trading and carbon-aware scheduling under synthetic market and network scenarios. | Strategic interaction, fairness, privacy, changing market rules and operational trials remain weakly represented. | [94–100] |
| Restoration, resilience and extreme-event operation | Damaged topology, DER flexibility envelopes, V2X support, expert demonstrations, batch constraints and cascading-failure states guide robust, adversarial or demonstration-assisted policies. | Expert knowledge and embedded optimizers reduce the need for unsafe exploration in rare emergency states. | Rare-event data, uncertainty calibration, recovery guarantees and validation against operator procedures remain major barriers. | [101–105] |
| Microgrid control and energy management | Power balance, inverter dynamics, storage limits, renewable forecasts and islanding constraints enter through explicit PIRL, Lyapunov-safe control, constrained actions, hierarchical policies and spatial–temporal states. | Reported designs separate supervisory learning from converter-level feasibility; one study includes power-HIL evidence. | Transfer across hardware, islanding modes, communications, market structures and timescales remains underexplored. | [106–112] |
| Multi-energy systems, energy hubs and networked microgrids | Electricity–gas–heat coupling, conversion devices and hard operating limits are handled through adaptive safety layers, constrained actor–critic methods, hierarchical or federated multi-agent learning and physics-informed rewards. | Coupled simulations show economic and resilience benefits when carrier balances and conversion constraints are represented explicitly. | Conversion-model uncertainty, cross-carrier assurance, sector-coupling transfer, scalability and field deployment remain open. | [18,113–123] |
| EV charging, V2G and aggregator services | Feeder and station capacities, voltage, deadlines, privacy, SoC/SoH, degradation and carbon signals are represented through projection, augmented Lagrangians, safe actor–critic methods, forecasting and digital twins. | Operational charging records and physics-aware battery models permit separate evaluation of user service, grid support and asset health. | Live closed-loop deployment, AC-network detail, user uncertainty, interoperability, privacy and joint battery–grid optimization need stronger treatment. | [124–137] |
| Onboard vehicle EMS and hybrid storage | Vehicle and powertrain dynamics, battery/supercapacitor limits and speed-planning constraints shape safe exploration, predictive filters, model-based planning and RL-assisted energy management. | Physical constraints make action correction and embedded-computation trade-offs explicit; limited real-vehicle evidence is available. | Drive-cycle transfer, battery aging, computational limits and integration with grid-facing services remain insufficiently tested. | [138–143] |
| Batteries, storage markets and degradation-aware control | SoC/SoE trajectories, thermal and electrochemical degradation, market obligations and network limits enter through differentiable projection, MPC–RL hybrids, model-based or lifelong learning and inverse RL. | High-fidelity battery models improve lifecycle awareness and expose the trade-off between flexibility value and health consumption. | Chemistry transfer, lifecycle experiments, fleet deployment and transparent joint valuation of grid service and asset health remain weak. | [19,144–149] |

(*continued on next page*)

**Table 4** *(continued)*

| Thematic cluster | Characteristic physical and learning design | Where the evidence is strongest | Main unresolved challenge | Studies |
| --- | --- | --- | --- | --- |
| Buildings, HVAC and district cooling | Thermal dynamics, comfort envelopes, reserve obligations and local PV/storage constraints are integrated through safe interaction rules, Gaussian-process world models, barrier functions and model-based control. | Emulators and building simulators report energy and flexibility benefits while preserving modeled comfort and service constraints. | Cross-building and climate transfer, occupant acceptance, commissioning and verified reserve delivery require operational evidence. | [150–155] |
| Demand response, HEMS and flexible loads | Appliance deadlines, user constraints, prices, communication latency and network limits are represented through safe multi-agent RL, batch/offline learning, digital twins and hybrid actions. | User-side flexibility is coordinated through price, device, comfort and network information. | Behavioral uncertainty, equity, observability, changing tariffs and persistence of response are rarely validated in the field. | [20,21,156–163] |
| Other industrial and transport energy-management applications | Compute–cooling–power coupling, ship-hotel loads and industrial process dynamics are addressed through model-based RL, safety shields, adaptive power caps, constrained process control and reward engineering. | Trace-based and real-data-informed simulations report coordination of energy use with service or production requirements. | Process-model validity, cyber-physical monitoring, industrial deployment and the computational energy footprint of AI control remain important gaps. | [22–27] |

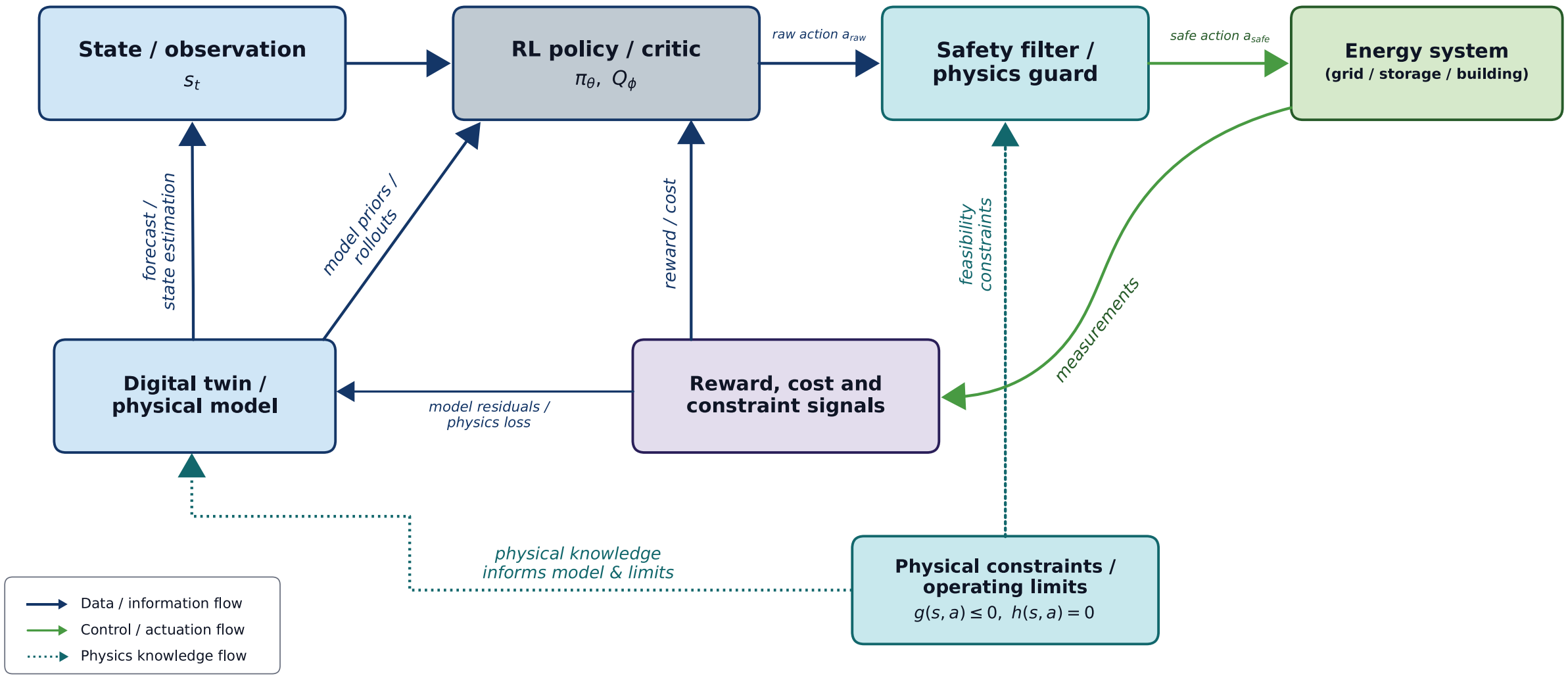

**Fig. 3.** Conceptual architecture of physics-informed safe RL for energy-system control. The learned policy proposes a raw action, while a physical guard or safety filter enforces modeled feasibility before deployment. Physical knowledge may also enter through state estimation, model rollouts, reward and cost signals, residual losses, graph priors, and operating limits.

therefore compared by the location of feasibility enforcement and the evidence supporting its validity.

Multi-agent studies address decentralization and scale. Graph-based safe RL aligns local coordination with feeder topology [33], while attention and consensus mechanisms exchange information among controllers [35,46]. Two-timescale and decentralized methods separate slower discrete equipment from faster inverter actions [38,39]. These architectures improve locality and coordination, but transfer to unseen, unbalanced, or reconfigured feeders remains weakly demonstrated.

Distribution-network operation extends these ideas from continuous voltage regulation to topology-changing and preventive decisions. Model-based RL, graph representations and safe reconfiguration methods incorporate network topology, DER availability, forecasts and security constraints into switching and scheduling decisions [72–84]. Such decisions may combine discrete and continuous actions and alter the network model on which the safety mechanism depends. Their assessment therefore needs to address both action feasibility and the validity of the controller and its guard after changes in topology or equipment availability.

Dynamic-control studies use stronger stability priors. Barrier-certified transient-stability control and barrier-function emergency control restrict unsafe trajectories [62,66]; Lyapunov regularization shapes transient and primary-frequency policies [64,69]; and risk-constrained or adaptive certified methods address inverter-dominated systems [61,63]. Their principal limitation is not the absence of a safety concept, but the difficulty of scaling certificates and validating their assumptions in large nonlinear AC systems with hybrid actions.

These approaches provide different forms of assurance. Constrained-policy and augmented-Lagrangian methods incorporate violations during policy optimization but generally do not establish pointwise feasibility. Action projection and explicit safety layers can enforce modeled operating limits at execution time, but their assurance depends on model validity and successful online correction. Barrier- and Lyapunov-based approaches can support stability or invariance claims when their assumptions are verified, whereas graph and multi-agent architectures primarily improve structural representation and coordination and do not provide a safety guarantee by themselves.

Fig. 4 contrasts these patterns. For deployment-critical applications, topology- or dynamics-aware learning requires an independently verifiable assurance mechanism, implemented either within the controller or as a separate feasibility or certification layer.

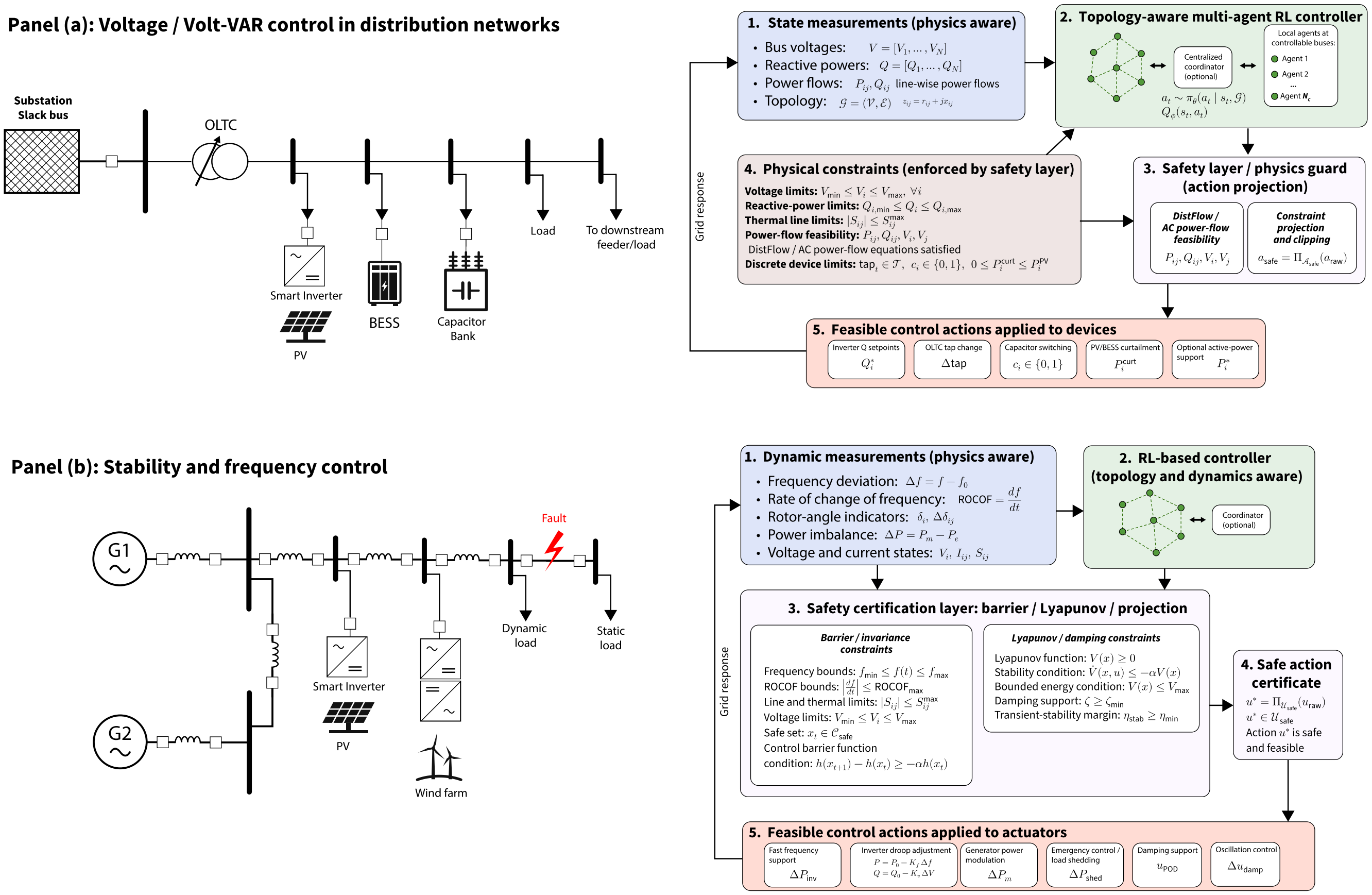

**Fig. 4.** Physics-informed and safe RL for voltage/Volt–VAR and stability/frequency control. Panel (a) illustrates topology-aware coordination under power-flow and device constraints. Panel (b) illustrates dynamic measurements and barrier-, Lyapunov-, or projection-based certification before corrective actions are applied.

#### *4.1.1. Critical gaps and research implications*

- **Gap 1 – transfer beyond fixed network models.** Most voltage and stability controllers are calibrated and tested on a limited set of feeder or transmission models. DistFlow safeguards, explicit safety layers, graph encoders, and model-augmented controllers improve physical structure within those settings [28,29,33,42,49], but evidence of reliable transfer to unseen feeders, unbalanced conditions, topology reconfiguration and discrete switching states, and substantially different inverter-penetration levels remains limited.
- **Gap 2 – validity of the safety model.** A guard is only as reliable as the model and operating region on which it is based. Linearized power-flow projections can lose accuracy under stressed voltage conditions, while learned or approximate models can drift as equipment parameters and network states change [28,29,31,49]. Few studies report explicit validity monitors, guard-failure detection, or fallback strategies when the assumed model becomes unreliable.
- **Gap 3 – scalable certification for hybrid AC dynamics.** Barrier and Lyapunov methods provide a stronger safety language than empirical violation reduction [62,64,66,69]. Their assumptions, however, become difficult to verify for large nonlinear AC systems containing discrete switching, saturation, protection logic, and heterogeneous inverter controls. Formal guarantees at realistic system scale therefore remain an open control and computation problem.
- **Gap 4 – operational and communication robustness.** Model-error and delay-aware studies show that sensing and communication assumptions materially affect safe control [31,48]. Nevertheless, latency, packet loss, asynchronous measurements, cyber-physical disturbances, and interaction with existing protection systems are rarely assessed together, and closed-loop experimental or field evidence remains sparse.

*Research implication.* In power-system control, an unsafe action can violate equipment limits or protection margins within one control interval. Topology-aware learning therefore requires assumption monitoring, real-time fallback control, and validation under structural and statistical distribution shifts.

### *4.2. OPF, dispatch, market operation and restoration*

OPF and dispatch expose the boundary between learning and optimization. Physics-informed real-time OPF embeds power-system structure in the learned decision map [87]. Sequential security-constrained OPF (SCOPF) combines expert knowledge with a safety layer [89], while chance-constrained dynamic OPF incorporates violation probabilities directly into the policy problem [90]. These approaches differ in whether they generate feasible actions by construction, correct candidate actions after policy inference, or incorporate expected constraint violations into policy optimization.

Model-informed and hybrid approaches extend this spectrum. Look-ahead AC OPF uses a model to represent future operating consequences [93]; graph-based safe RL handles topology and hybrid actions [86]; a hybrid knowledge–data approach to SCOPF learns from optimization structure [92]; and the contextual comparator on transient-security-aware dispatch incorporates post-fault security into training and evaluation [17]. In these designs, learning approximates recurring structure, while physical solvers or security models retain responsibility for the constraints they represent.

Market-facing applications introduce a second feedback loop because prices and bids respond to the actions of other participants. Safe virtual-power-plant bidding, model-based market clearing, adversarial economic dispatch, low-carbon dispatch, network-constrained peer-to-peer trading, and joint bidding–maintenance formulations combine economic adaptation with network and asset constraints [94–100]. Most policies are trained against a fixed market model, whereas deployment involves changing participant strategies and market conditions.

Restoration and resilience extend the same design question to damaged-system and rare-event states. Typhoon-resilience control in distribution systems combines aggregated DER flexibility with robust safe RL to address source–load uncertainty and frequency-security constraints during extreme weather [101]; demonstration-guided restoration learns from expert solutions in islanded microgrids [103]; and cascading-failure mitigation adjusts a limit passed to a lower-level direct-current OPF problem rather than replacing the optimizer [105]. Expert solutions and embedded optimization reduce reliance on unsafe trial-and-error data in these applications.

Across these approaches, physics may be embedded in the actor [87], represented by graph and hybrid-action structure [86], enforced through a post-decision safety layer [89], included in constrained or chance-aware policy updates [85,90], or supplied through optimization-derived gradients and hybrid knowledge [92]. Model-informed planning [93] and training that accounts for transient security [17] extend the control loop without being equivalent to action projection.

For abnormal conditions, feasible-envelope aggregation and adversarial observation perturbations prepare a policy for uncertain outages [101]; expert demonstrations regularize restoration learning [103]; and an embedded direct-current OPF problem converts the learned signal into a conventional corrective dispatch [105].

Figs. 5–7 organize these methods by control loop, abnormal-event extension, and security concern. Fig. 5 shows the alternative locations at which physics can enter the shared RL–OPF loop; Fig. 6 isolates the corresponding extreme-event and restoration variants; and Fig. 7 compares security concerns and physical-model integration.

#### *4.2.1. Critical gaps and research implications*

- **Gap 1 – fragmented security horizons.** Multi-period operation, stochastic feasibility, $N - 1$ security, transient stability, and post-event restoration are usually treated as separate learning problems [17,85,89,90,93,101,103,105]. A dispatch that is feasible over a look-ahead horizon may still be insecure after a contingency, while a restoration policy trained on damaged states may not support preventive operation. Joint formulations spanning preventive, corrective, and recovery decisions remain rare.
- **Gap 2 – unclear boundaries of hybrid assurance.** Embedded power-flow layers, safety projections, optimization-derived gradients, learned surrogates, and lower-level OPF controllers distribute responsibility differently between the agent and the solver [87,89,91–93,105]. Many papers report improved feasibility or speed without characterizing solver failure, approximation error, conservatism, or the conditions under which the hybrid architecture ceases to provide the claimed protection.
- **Gap 3 – rare-event evidence and distribution shift.** Robust training, expert demonstrations, and constrained lower-level control reduce the need for unsafe exploration in resilience applications [101,103,105]. However, extreme-event models provide only a small sample of possible damage patterns, restoration trajectories, and correlated failures. Stress testing across unseen event classes, degraded communication, and changing DER availability is still insufficient.
- **Gap 4 – market–physics co-design.** Bidding, market clearing, economic dispatch, maintenance, and peer-to-peer trading are increasingly treated with safe RL [94–100]. Yet market response is often learned against fixed participant behavior, while network feasibility is handled separately. Strategic adaptation, settlement risk,

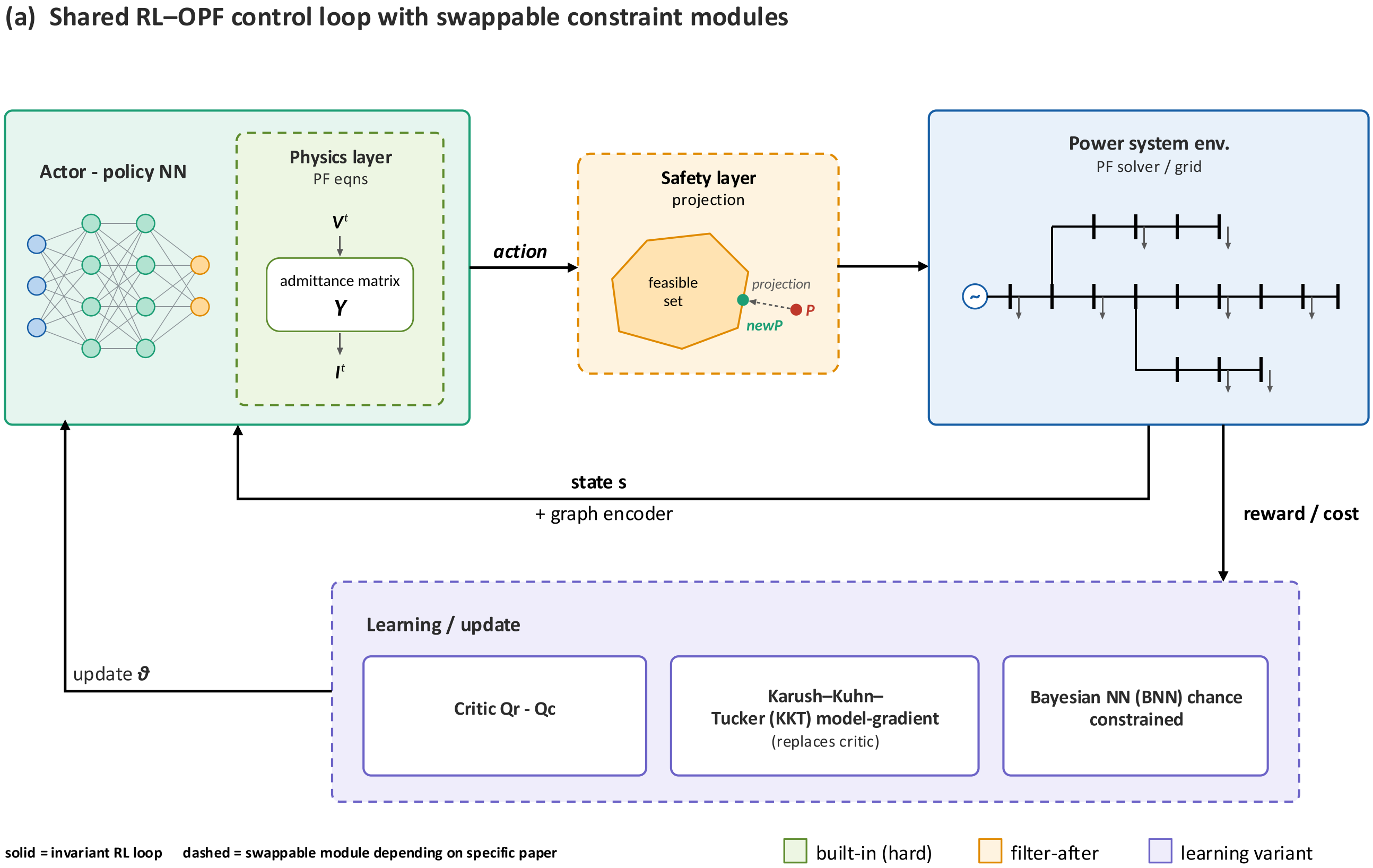

**Fig. 5.** Shared RL–OPF control loop for temporal, contingency, and transient-security dispatch. Dashed modules show alternative locations for physical information: actor structure, graph and hybrid-action encoding, post-decision safety correction, constrained or chance-aware updates, optimization-derived gradients, look-ahead models, and transient-security training [17,85–93].

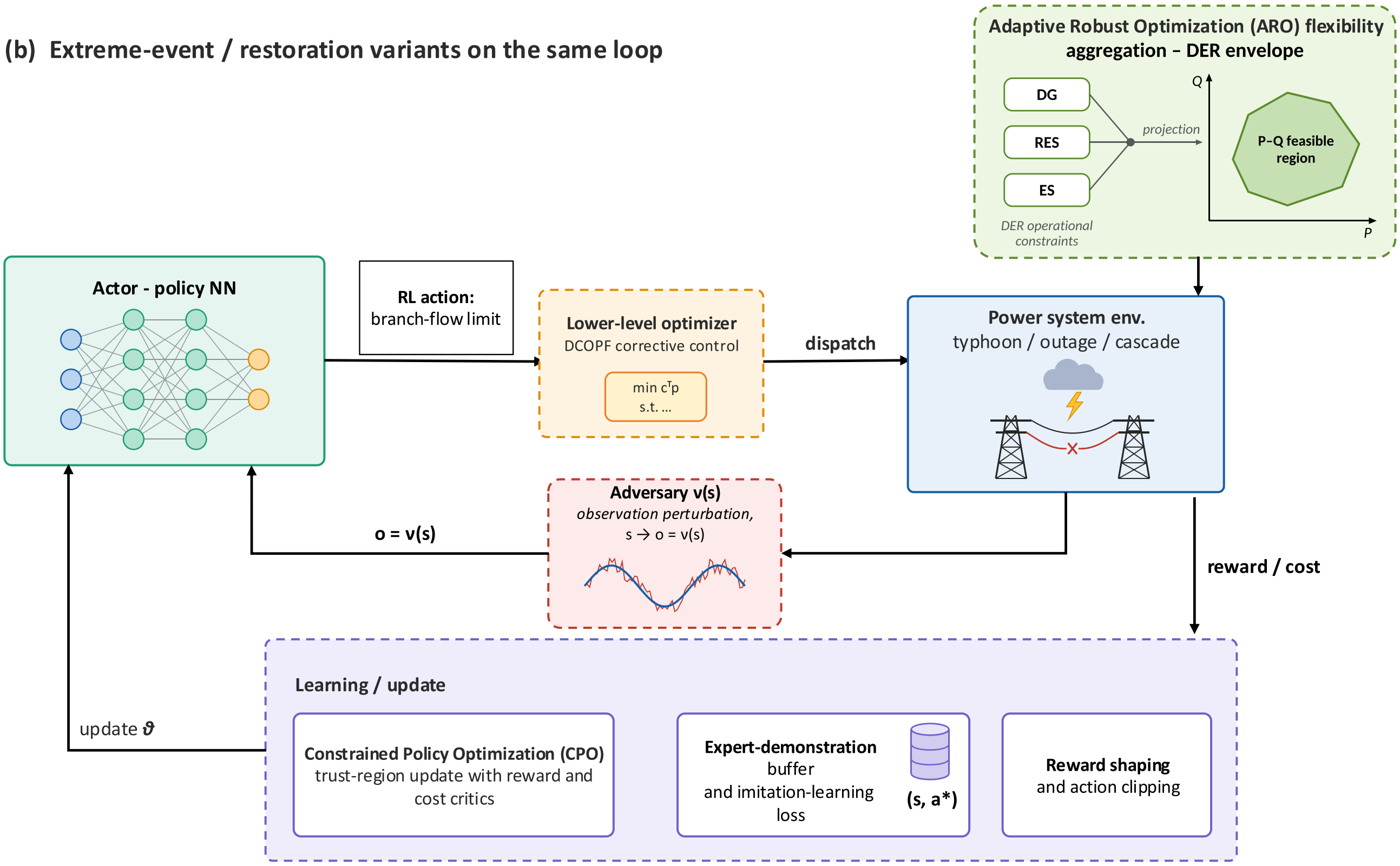

**Fig. 6.** Extreme-event and restoration variants of the RL–OPF loop. The adaptive robust optimization inset schematically represents the DER flexibility aggregation described in [101]; the adversarial-training element is also based on [101]. The expert-demonstration and cascading-failure components represent methods reported in [103,105].

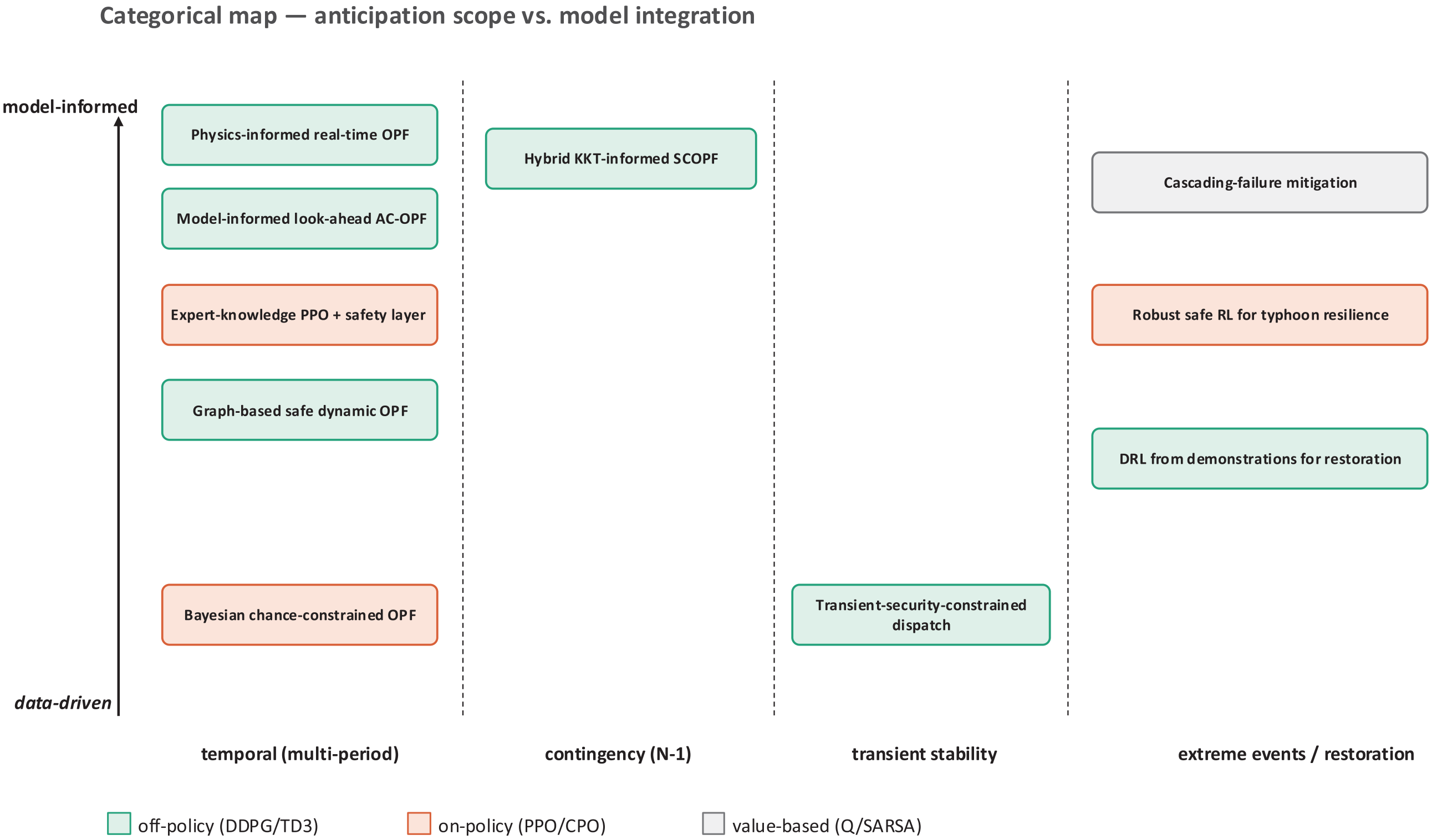

**Fig. 7.** Categorical map of representative RL-based OPF, dispatch, and restoration studies by security concern and physical-model integration [17,85–93,101,103,105]. Vertical position denotes qualitative model integration; architecture, training data, gradients, projections, and embedded solvers were not placed on a common quantitative scale.

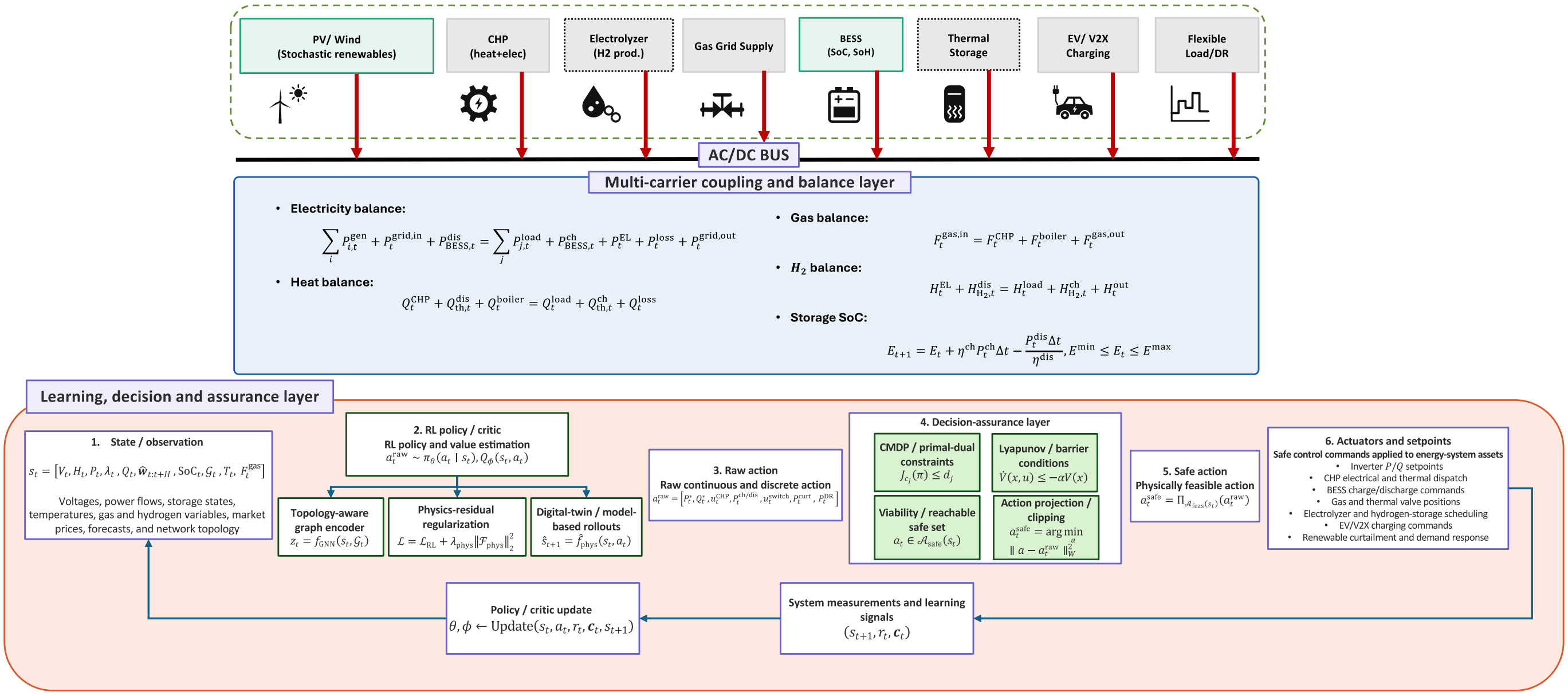

**Fig. 8.** Conceptual architecture of a multi-energy microgrid controlled by physics-informed safe RL. The coupling layer represents carrier balances and storage dynamics, while the safety layer separates learned coordination from non-negotiable feasibility constraints applied to physical actuators.

market power, and physical security need to be evaluated within the same closed loop.

- **Gap 5 – real-time scalability and fallback.** Graph and hybrid knowledge–data approaches improve scalability for changing topology and large security-constrained problems [86,91,92]. Operational readiness also requires bounded inference and correction time, deterministic fallback behavior, and evidence that the controller remains useful when the embedded optimization problem is infeasible or the solver misses its deadline.

*Research implication.* RL-based OPF should augment established optimization without obscuring responsibility for system security. A layered architecture can use learning to anticipate recurring structure and physical optimization to verify or correct critical decisions. The complete loop must then be evaluated against real-time, market, contingency, and recovery requirements.

## *4.3. Microgrids, multi-energy systems and energy hubs*

### *4.3.1. Scope, control hierarchy and evidence base*

Microgrids and integrated energy systems combine renewable generation, storage, controllable loads, and heterogeneous conversion assets under tightly coupled constraints [164–166]. Control hierarchy is essential to interpreting the evidence. Fast embedded loops regulate converter current, voltage, and frequency, whereas supervisory energy-management layers schedule generation, storage, imports, and flexible demand over longer intervals [3,167,168]. Most reviewed RL studies act at the supervisory or secondary level; they do not replace protection or primary converter control. Economic setpoint quality should therefore not be presented as equivalent to certified inverter behavior.

Safe and physics-informed RL are relevant because uncertainty and physical coupling occur simultaneously. Loads and renewable generation vary, storage systems age, and conversion parameters drift, while limits on voltage, frequency, pressure, temperature, ramp rates, and SoC remain binding [114,118,119,124,169]. In the reviewed designs, learned policies handle economic or supervisory coordination, physical models and estimators supply structured state information, and an independent feasibility layer checks or corrects commands before actuation. In sector-coupled systems, this layer must preserve separate electricity, gas, heat, cooling, and hydrogen balances as well as the conversion relations between them. Fig. 8 shows these roles.

### *4.3.2. Physics injection and safety mechanisms*

Physical knowledge can enter at several points that should not be conflated. As a contextual example outside the coded corpus, Duan et al. trained a voltage-control agent through AC power-flow simulations and voltage-security rewards [170]; the physics determines transitions and evaluation, but is not embedded in the policy. Wu et al. provide a clearer explicit PIRL example by incorporating OPF equations into real-time decision learning [87]. Physics-informed neural networks and related surrogates can regularize learned states or dynamics through governing-equation residuals [171,172]. At the action interface, differentiable optimization, predictive safety filters, and control-barrier-function corrections map raw actions to a modeled safe set [173–175].

Three safety patterns recur. Lyapunov or barrier information can restrict policy improvement or certify a local safe set [176,177]. Action projection can correct each command before execution, as illustrated by physics-informed multi-energy control and hard adaptive safety layers [118,119]. Constrained Markov decision processes and primal–dual methods instead optimize reward subject to cumulative cost limits [178–180], with examples ranging from Lyapunov-safe microgrid management [107] and spatial–temporal energy-management systems [112] to constrained multi-energy dispatch [115] and multi-network community operation [123]. Expected cumulative constraints do not by themselves guarantee instantaneous feasibility; empirical constraint compliance is not a formal certificate unless the assumptions and proof apply to the implemented physical model.

Distributed coordination introduces another injection point. Federated multi-agent RL aggregates locally trained models without centralizing raw microgrid data, following the iterative model-averaging principle of federated learning [181]. In the included multi-microgrid study, physics enters mainly through self-sufficiency and device constraints in the reward [122]. This improves privacy and scalability but does not create a hard feasibility guarantee. Table 5 summarizes the mechanism mix across microgrid and multi-energy applications, including studies whose primary classification lies in a neighboring domain.

**Table 5**
Physics-integration mechanisms identified in microgrid and multi-energy RL applications.

| Mechanism | Physical integration | Typical approaches | Main limitation |
| --- | --- | --- | --- |
| State and representation | Network topology, energy states, forecasts, thermal and storage variables | Graph RL, physics-aware observations | Improves awareness but does not guarantee feasibility |
| Reward and cost design | Physical penalties, operational costs, degradation or comfort objectives | Physics-shaped rewards, cost-aware RL | Requires careful weighting and tuning |
| Constraint-based learning | Operational constraints and feasible regions | CMDP, Lagrangian and primal–dual RL | Constraint formulation may be difficult |
| Action assurance | Feasibility correction before execution | Safety layers, shielding, projection methods | Additional computational effort |
| Model-based integration | Physical simulators, digital twins and predictive models | Hybrid RL, model-based rollouts | Sensitive to model mismatch |
| Architecture-level priors | Embedded equations, graph structures and differentiable components | Physics-informed networks and differentiable layers | Higher implementation complexity |

#### *4.3.3. Energy hubs and sector-coupled systems*

Energy hubs couple electricity, gas, heat, cooling, and hydrogen through conversion and storage devices [164–166]. A dispatch action can therefore violate several balances at once, and an error in one carrier can propagate within the same decision interval. Independent single-carrier guards are insufficient when CHP, heat pumps, electrolyzers, boilers, batteries, thermal storage, and network constraints interact.

The reviewed formulations cover a spectrum. Integrated electricity–gas operation uses safe RL with coupled network constraints [114]; constrained integrated-energy-system dispatch restricts the action-security domain [115]; physics-informed multi-energy control applies action correction [118]; adaptive safety layers impose hard modeled constraints [119]; smart energy-hub control combines real-time RL with feasibility handling [120]; and multi-network community operation uses safe techno-economic optimization across electricity, gas, and heat [123]. Across these papers, the unresolved issue is whether the multi-carrier model remains valid under changing conversion efficiencies, seasonal regimes, and network states.

#### *4.3.4. Critical gaps and research implications*

- **Gap 1 – experimental evidence.** Within this application family, the inverter trajectory-tracking study [106] provides the clearest power-HIL evidence. The adaptive multi-energy safety-layer study [119] is simulation-based, not HIL. No included sector-coupled controller provides multi-carrier HIL or field evidence.
- **Gap 2 – benchmark specificity.** Most policies are calibrated on one network, market, or equipment configuration. The review did not identify an open benchmark that combines electrical, thermal, gas, or hydrogen coupling with stochastic renewables and configurable safety constraints. Safety Gym [182] illustrates the value of standardized safe-exploration benchmarks in another domain but does not provide an energy-system benchmark for multi-carrier coupling.
- **Gap 3 – degradation and lifecycle accounting.** Battery, converter, thermal-storage, and hydrogen-component degradation are rarely represented as cumulative constraints. Degradation-aware vehicle-to-grid and fast-charging studies [124,146,149], together with empirical battery-aging models [169], show that lifecycle effects can be quantified. Lifecycle-aware control should constrain degradation within an explicit lifetime budget and compare the resulting asset cost with the compensated value delivered to the grid and users.
- **Gap 4 – multi-carrier assurance.** Control-barrier-function, predictive-filter, Lyapunov, constrained Markov decision process, and primal–dual methods provide useful single-system foundations [174–179,183,184]. Their assumptions are difficult to extend to nonconvex, nonsmooth, mixed-integer multi-carrier feasibility sets. Formal cross-carrier guarantees therefore remain an open theoretical and implementation problem.
- **Gap 5 – communication-aware safety.** Latency, packet loss, asynchronous measurements, and topology changes can invalidate a guard that assumes a synchronized state. One included study explicitly models communication delay for decentralized inverter control [48], but no microgrid or energy-hub method in the corpus demonstrates a formal guarantee robust to realistic communication failures.

*Research implication.* Multi-energy systems place additional demands on safety mechanisms because energy carriers have different dynamics, units, constraints, and controllability. A sector-coupled controller must represent these differences explicitly, coordinate continuous and discrete conversion decisions, and report the validity range of every carrier model. This is necessary for renewable integration, electrification of heat and transport, hydrogen coordination, and local resilience without assigning unpriced flexibility costs to another carrier. These requirements inform the cross-domain design principles in Section 5.3.

### *4.4. EV charging, V2G, batteries and transport energy management*

Electric-vehicle charging and vehicle-to-grid (V2G) operation sit at the intersection of feeder constraints, user deadlines, privacy, and storage state. Operational Open Charge Point Protocol (OCPP) data support tariff-aware safe charging [128]; constrained fast-charging control links station power to voltage and peak limits [132]; augmented-Lagrangian scheduling balances emissions-related and operational objectives [133]; and large-scale physics-informed charging incorporates power-system-voltage constraints [137]. Grid limits, user service, and environmental objectives require separate variables or constraints rather than a single aggregate reward.

Storage studies expose a lifecycle trade-off. Degradation-aware V2G uses an electrochemical digital twin [124]; adaptive and lifelong fast-charging methods model electrochemical or health constraints [146,149]; and utility-scale battery control and imbalance participation combine economic decisions with model predictive control or explicit operating limits [144,147]. Cycling may provide net value when compensation exceeds the associated degradation cost and operation remains within an explicit lifetime budget. Evaluation therefore requires both service value and asset-health effects.

Onboard energy-management studies address related real-time physical constraints. The transport applications also include ship energy management and cruise-ship hotel systems [22,23], classified in the mixed industrial/transport cluster in Table 3. Physics-informed exploration reduces infeasible power-split actions [140]; rationally safe control of hybrid vehicles and predictive safety filtering correct candidate allocations [138,142]; and real-vehicle eco-driving provides rare evidence beyond offline simulation [139]. Their relevance to grid-facing EV control lies in the shared need to coordinate performance, safety, and battery health under real-time computation limits. Fig. 9 summarizes the information and assurance paths shared by charging and onboard control.

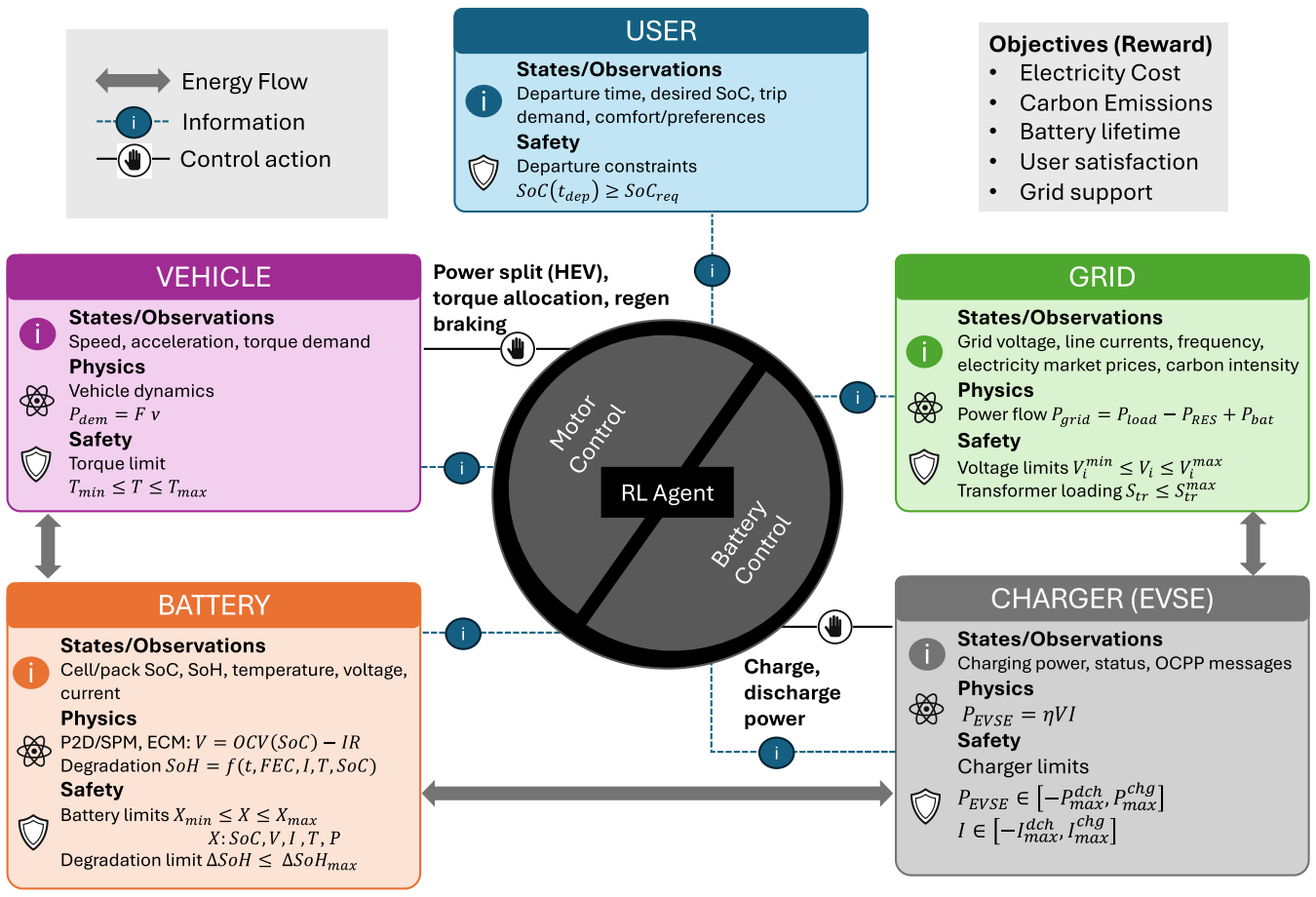

**Fig. 9.** Interaction of physics-informed and safe RL in EV charging, V2G, and onboard energy management. The agent combines user, vehicle, battery, charger, and grid observations, while physical models and operational guards constrain vehicle power allocation and bidirectional charging.

#### *4.4.1. Critical gaps and research implications*

- **Gap 1 – cross-layer feasibility and user service.** Grid-aware charging must satisfy feeder limits, charger capabilities, mobility requirements, and contractual deadlines at the same time [128,132,133,137]. Existing studies commonly simplify at least one of these layers, so feasibility at the charger or battery level does not necessarily imply acceptable network or user performance.
- **Gap 2 – transferable lifecycle models.** Electrochemical twins and health-aware charging include degradation in the control objective [124,146,149], and empirical aging models supply supporting parameters [169]. Their transfer across cell chemistries, temperatures, usage histories, and pack designs, and under different levels of SoH-estimation uncertainty, remains weakly established. A health-aware policy therefore requires uncertainty bounds and periodic recalibration in addition to a nominal degradation penalty.
- **Gap 3 – fleet-scale uncertainty, privacy, and communication.** Arrival times, dwell duration, requested energy, user opt-out behavior, charger availability, and communication quality jointly determine aggregate flexibility. Operational OCPP data improve realism [128], but large-scale closed-loop evidence for decentralized or privacy-preserving control under communication failures is still limited.
- **Gap 4 – transfer between onboard and grid-facing control.** Onboard energy-management studies use physics-informed exploration and predictive safety filtering [138,140,142], but vehicle power-split feasibility and distribution-network feasibility are different control problems. Their integration requires explicit coordination between drivetrain, battery, charger, aggregator, and feeder timescales.
- **Gap 5 – operational value and accountability.** A controlled vehicle trial provides field evidence [139], while multi-site charging is evaluated in simulation using operational session records [128]. The literature seldom closes the loop between service revenue, user inconvenience, battery degradation, and responsibility when a grid or mobility commitment is not delivered.

*Research implication.* EV and battery control must account simultaneously for grid flexibility, user service, and asset lifetime. Deployment studies should report service guarantees, health budgets, privacy and communication assumptions, grid value, and measured effects on vehicles and users.

### *4.5. Buildings, demand-side flexibility, data centers and industrial energy systems*

Buildings, HVAC systems, demand-response resources, and data centers provide thermal, demand-side, and computational flexibility. The relevant physics differs across applications, but each controller must shift energy or workload while preserving comfort, equipment limits, service-level obligations, and modeled network constraints. Earlier demand-response reviews classify algorithms and objectives [1]; this review also records the physical prior, injection point, safety mechanism, and validation evidence.

Safe building control uses interaction rules or action projection to preserve comfort and grid-service constraints [150]. Resilient proactive scheduling for a commercial building accounts for correlated demand response and extreme conditions [163]. Batch RL treats demand response in an unknown network as an offline safety problem [162], while district-cooling controllers use barrier or safe RL formulations to deliver grid-regulation and reserve services without interrupting thermal service [154,155]. Industrial thermal-process control is represented by the organic Rankine cycle study [27], which retains its industrial-cluster assignment in Table 3. Evaluation must therefore include energy use, comfort, service delivery, and network effects.

Model-based HVAC control uses a Gaussian-process world model to reduce unsafe exploration [152]. Data-center studies couple workload, information-technology power, cooling, and local energy resources through adaptive power caps or learned environment models [24–26]. Validation remains dominated by simulators, emulators, operational traces, and single-system studies; transfer across climates, buildings, and operating conditions is not yet established.

Fig. 10 summarizes resource states, control components, physics and safety mechanisms, flexibility responses, and grid or sustainability outcomes across these applications.

#### *4.5.1. Critical gaps and research implications*

- **Gap 1 – transfer across buildings, climates, and operating practices.** Safe building and model-based HVAC controllers are usually calibrated for one envelope, plant configuration, climate, or occupancy pattern [150,152,163]. Cross-building transfer is difficult because thermal parameters, control authority, sensor quality, and comfort expectations vary simultaneously.
- **Gap 2 – human and service-aware assurance.** Comfort, service continuity, and user participation cannot be represented reliably by a single deterministic temperature band or price response. District-cooling and demand-response studies provide useful safety formulations [154,155,162], but uncertainty in occupancy, preferences, overrides, and service-level obligations remains incompletely represented.
- **Gap 3 – hidden network constraints.** Flexible loads are often optimized using building-level or price signals while the distribution network is only partially observed. Batch network-safe demand response addresses unknown grid limits [162], yet scalable assurance under changing feeder conditions and aggregated third-party control remains unresolved.
- **Gap 4 – computation–cooling–electricity co-optimization.** Data-center methods couple workload, power caps, cooling, and local energy resources [24–26]. The literature still lacks common evidence for jointly preserving computing service, thermal reliability, grid commitments, and the energy and carbon cost of the learning infrastructure itself.
- **Gap 5 – operational baselines and distribution of value.** Flexibility performance depends on the counterfactual baseline, occupant or customer burden, rebound effects, and the allocation of revenue. These factors are rarely evaluated together, making it difficult to distinguish efficient flexibility from deferred consumption or transferred discomfort.

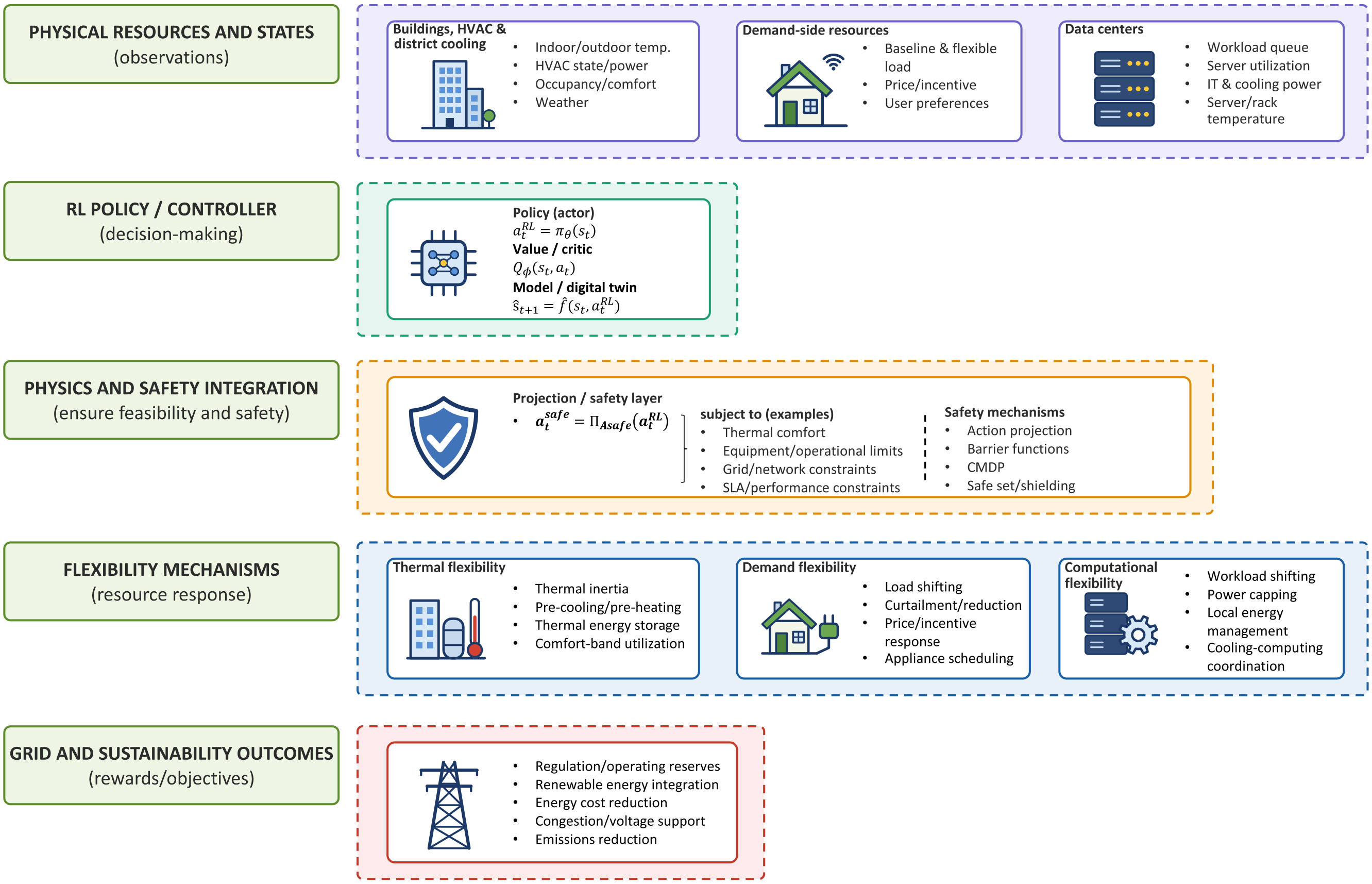

**Fig. 10.** Summary of physics-informed, safe, constrained, and model-based RL for thermal, demand-side, and computational flexibility in buildings, HVAC and district-cooling systems, demand-response resources, and data centers. Representative studies for the three application groups are reported in [24–26,150,152,154–156,161–163], with residential demand response [21] providing a contextual comparison.

*Research implication.* Buildings and data centers are where system-level flexibility directly affects end-user experience and service quality. Safe RL in this domain should therefore be evaluated not only by energy or cost reduction, but by its ability to preserve comfort and computing service, remain transferable under uncertain use, and distribute flexibility value transparently among occupants, facility operators, aggregators, and the grid.

## 5. Cross-domain comparison and design principles

The following comparison distinguishes how physical knowledge supports learning from how constraints are enforced.

### 5.1. Chronological perspective

Table 6 summarizes representative developments by the year of the cited journal issue or conference edition. The timeline groups coexisting approaches by publication year; validation maturity is assessed separately for each study.

### 5.2. Comparison of mechanisms

Table 7 compares the mechanisms introduced in Section 3. The comparison is qualitative because the studies use different systems, objectives, and test conditions. Several mechanisms can be combined within one controller.

Validation maturity is assigned to each study from its evaluation setting and proximity to operation using levels V1–V5. Methodological quality also depends on experimental design, baselines, uncertainty reporting, reproducibility, and whether the evidence supports the claimed property.

### 5.3. Transferable design principles

The comparisons above suggest six design principles that recur across application domains.

1. **Specify the role of physics and the required assurance.** Identify whether physical knowledge structures learning, predicts outcomes, or constrains decisions, and state the property being claimed. Equation-informed OPF, constrained EV scheduling, and barrier-based control support different claims about learning and constraint satisfaction and should be compared accordingly [62,87,133,154].
2. **Specify constraint checks and fallback actions.** Pair adaptive decisions with an explicit assurance mechanism suited to their dynamics and timescale, whether incorporated into a verified controller or implemented as an independent filter. Distinguish a pointwise check from predictive feasibility and specify behavior when the check fails, is infeasible, or exceeds the available computation time [29,89,118,119,142,147].
3. **Define and monitor model validity.** State the operating region, uncertainty assumptions, calibration evidence, and conditions requiring recalibration or fallback. Studies involving model errors and model-based control across networks, batteries, and HVAC motivate explicit tests of mismatch and drift [31,75,146,152].
4. **Report service, constraint and lifecycle outcomes separately.** Report constraint compliance, user service, economic value, emissions-related objectives, and asset health separately. Represent cumulative resource consumption with appropriate states, costs, or budgets, while evaluating the value delivered.

**Table 6**
Illustrative chronology of methodological developments represented in the reviewed literature.

| Year | Methodological emphasis | Representative examples |
|---|---|---|
| 2020 | Constraint-aware energy control | Safe off-policy Volt–VAR control, constrained distribution-network operation and constrained EV charging connect learned decisions with modeled operating limits [45,82,135]. |
| 2021 | Barriers and distributed safe policies | Barrier-function emergency control and safe policy learning for networked microgrids address unsafe trajectories and distributed resource coordination [66,121]. |
| 2022 | Models, stability priors and energy hubs | Model-augmented Volt–VAR control, Lyapunov-regularized transient-stability control and safe energy-hub operation illustrate different roles for predictive models and constraints [49,64,120]. |
| 2023 | Safety layers and barrier-based control | Inverter safety layers, adaptive hard-constraint layers for multi-energy management and barrier-based district-cooling control illustrate explicit handling of modeled constraints across electrical, multi-energy and thermal applications [29,119,154]. |
| 2024 | Structured coordination and physics-guided exploration | Graph-based Volt–VAR control, federated microgrid learning with physics-informed rewards and vehicle exploration strategies use topology, operational knowledge or physical limits within learning [42,122,140]. |
| 2025 | Hybrid model–policy and predictive-control designs | Physics-informed OPF, predictive safety filtering for vehicle storage allocation and safe model-based HVAC control integrate decision structure, action checks or learned dynamics into the control loop [87,142,152]. |
| 2026 | Lifecycle-aware storage and RL–MPC integration | Degradation-aware V2G and lifelong health-aware charging address battery aging [124,149]; combined RL–MPC incorporates a learned value function into constrained battery control [147]. |

**Table 7**
Cross-domain comparison of physics integration and constraint handling. References are illustrative applications or methodological foundations already discussed in the review. Assurance depends on each implementation and its stated assumptions.

| Mechanism and examples | Point of integration and intended benefit | Form of assurance | Requirements and limitations |
|---|---|---|---|
| Reward and cost shaping [122,124] | Physical penalties, health signals, and operating objectives guide learning and long-horizon trade-offs. | Empirical compliance; a favorable reward does not establish hard constraint satisfaction. | Requires calibrated weights and meaningful physical signals. Aggregate reward can conceal individual violations and competing objectives. |
| Equation-informed learning [87,106] | Equations and physical structure enter learning objectives or decision maps to guide representation and policy learning. | Consistency depends on the formulation; a residual penalty alone is not an action-level certificate. | Requires an informative prior and validity checks. Approximation error, loss weighting, and model mismatch can limit transfer. |
| Graph and structured architectures [33,86,112] | Topology and spatial–temporal structure inform observations, actors, critics, or coordination. | No constraint guarantee from architecture alone; assurance relies on the accompanying mechanism. | Requires network and state information. Unseen topologies, communication failures, and equipment changes require explicit testing. |
| Constrained policy optimization [85,90,133,178,179] | Physical or service requirements become cost or chance constraints during policy improvement. | Expected cumulative-cost or specified probabilistic constraints; generally not pointwise feasibility. | Requires cost estimates, thresholds, and uncertainty assumptions. Function approximation, optimization error, and distribution shift can affect compliance. |
| Action projection and safety layers [28,29,89,118,119] | Candidate actions are checked or corrected using modeled operating limits before execution. | Modeled feasibility conditional on valid states, constraints, and a feasible solution obtained within the control interval. | Requires a reliable model and correction procedure. Infeasibility, missing constraints, delay, and mismatch require fallback behavior; future feasibility needs separate analysis. |
| Predictive filters and RL–MPC hybrids [142,147,174] | Predictive dynamics and optimization check future consequences and temporal coupling. | Recursive feasibility or safety only where established for the specific formulation. | Requires predictive models, online computation, and suitable terminal or backup conditions. Horizon, uncertainty, and conservatism affect performance. |
| Lyapunov and barrier mechanisms [62,64,69,154,175,184] | Stability or safe-set conditions enter policy learning, verification, or action filtering. | Verified conditions can support stability or invariance; regularization alone is not a certificate. | Requires appropriate functions and verified conditions within a stated validity region. Uncertainty, hybrid actions, and scale complicate certification. |
| Model-based learning and predictive models [24,25,75,146,152] | Physical, learned, or hybrid dynamics support prediction and simulated experience. | No safety guarantee from the model alone; claims depend on model validation and the controller. | Requires calibration and maintenance. Prediction errors and model drift can compromise learning and simulated stress-test conclusions. |

Coupled-energy, EV, battery, and thermal-flexibility studies illustrate these distinct requirements [114,123,124,133,149,154].

5. **Test the information and timing conditions of use.** Evaluate state-estimation error, delayed or missing messages, computation time, and relevant topology or regime changes. Communication-delay analysis, changing network availability, and topology-aware control illustrate these operating conditions [48,84,86]. Include the proposed fallback actions in the evaluation.
6. **Match evidence to the deployment claim.** Compare alternatives under consistent baselines, constraints, tolerances, and computational budgets; report violations and interventions alongside reward. Distinguish simulation, operational-data replay, hardware interaction, and live closed-loop operation. The power-HIL, OCPP-data, and real-vehicle examples provide evidence for different operating conditions [106,128,139].

### *5.4. Deployment requirements and research priorities*

Comparative studies need common scenarios, constraint definitions, and computational budgets to test performance under model error and changes in network structure. Open environments and reusable control frameworks can support such tests [51,77]. Model-based rollouts provide additional simulated experience [185,186]; their usefulness depends on how well the model represents the operating conditions being tested.

Operational trials should specify the permitted scope of autonomy, operator intervention, fallback actions, and responsibility for unmet services. Evaluation should cover asset aging, comfort or computing-service impacts, operating cost, carbon intensity, and computational burden, including how costs and benefits are distributed among users.

**Table 8**
Validation maturity levels and evidence requirements for RL-based energy control.

| Level | Evidence type | Implication |
| --- | --- | --- |
| V1 | Conceptual, simplified or proof-of-concept simulation | Demonstrates algorithmic feasibility |
| V2 | Standard benchmark simulation | Enables comparison under controlled conditions |
| V3 | High-fidelity simulation/co-simulation, digital twins, operational-data replay or large-scale real-time simulation | Evaluates behavior under detailed models or recorded operating conditions |
| V4 | Controller-HIL, power-HIL or laboratory hardware | Tests implementation on physical hardware |
| V5 | Controlled field trials or live operational validation | Evaluates performance in a physical operating environment |

## 6. Validation, reproducibility and deployment evidence

Validation remains concentrated in simulation (Table 8): 131 of 150 studies (87.3%) are at V1 or V2, whereas three (2.0%) reach V4 or V5. The physical evaluations comprise power-HIL inverter trajectory tracking [106], direct laboratory inverter control [32], and a controlled off-road vehicle trial [139]. Tariff-aware charging is evaluated in a simulation reconstructed from multi-site OCPP records [128].

Reproducibility remains weak. Studies use different feeders, reward weights, tolerances, baselines, and violation metrics, and code or data are rarely released. PowerGym provides an open Volt–VAR environment [51], while CommonPower supplies reusable safe-control infrastructure [77]. Shared environments cannot remove all domain differences, but they can expose whether an apparent gain comes from the algorithm, benchmark, or constraint definition.

Validation has two layers. Physical validity assesses whether the controller remains feasible under AC power flow, topology changes, saturation, forecast error, communication delay, and model drift. Sustainability validity assesses whether it reduces emissions or cost without unacceptable degradation, comfort loss, inequity, maintenance burden, or computational energy use. A method can succeed on one layer and fail on the other.

## 7. Conclusions

Physics-informed and safe RL comprise several architectures with distinct functions. Physical knowledge may structure observations, regularize learning, predict future states, define feasible actions, or certify a local operating region. These functions are complementary but not interchangeable. In the reviewed studies, hybrid architectures are easier to audit when learning handles adaptation and an independently testable physical or optimization-based mechanism enforces mandatory limits. The required safeguard and validation evidence depend on the dynamics and consequences of each application.

For grid operators, aggregators, building managers, transport fleets, and technology providers, evaluation should cover the complete controller under its intended operating conditions. This includes the validity of the physical model, behavior during uncertainty or communication failures, fallback actions, and evidence from simulation, hardware, or field operation. Asset health, service quality, operating cost, and the distribution of flexibility benefits should be assessed alongside constraint compliance.

## Declaration of Generative AI and AI-assisted technologies in the writing process

During the preparation of this work, the authors used OpenAI ChatGPT to improve the writing and language of the manuscript. The authors reviewed and edited the content as needed and take full responsibility for the content of the publication.

## Funding

This work was supported by grant RYC2021-033477-I, funded by MCIN/AEI/https://doi.org/10.13039/501100011033 and the European Union NextGenerationEU/PRTR.

## Declaration of competing interest

The authors declare that they have no known competing financial interests or personal relationships that could have appeared to influence the work reported in this paper.

## Data availability

The study-level coding data supporting the findings of this review are available from the corresponding author on reasonable request.

## References

[1] Vázquez-Canteli JR, Nagy Z. Reinforcement learning for demand response: a review of algorithms and modeling techniques. Appl Energy 2019;235:1072–89. https://doi.org/10.1016/j.apenergy.2018.11.002

[2] Glavic M. (Deep) reinforcement learning for electric power system control and related problems: a short review and perspectives. Annu Rev Control 2019;48:22–35. https://doi.org/10.1016/j.arcontrol.2019.09.008

[3] Cao D, Hu W, Zhao J, Zhang G, Zhang B, Liu Z, et al. Reinforcement learning and its applications in modern power and energy systems: a review. J Mod Power Syst Clean Energy 2020;8(6):1029–42. https://doi.org/10.35833/MPCE.2020.000552

[4] Chen X, Qu G, Tang Y, Low S, Li N. Reinforcement learning for selective key applications in power systems: recent advances and future challenges. IEEE Trans Smart Grid 2022;13(4):2935–58. https://doi.org/10.1109/TSG.2022.3154718

[5] Al Sayed K, Boodi A, Sadeghian Broujeny R, Beddiar K. Reinforcement learning for HVAC control in intelligent buildings: a technical and conceptual review. J Build Eng 2024;95:110085. https://doi.org/10.1016/j.jobe.2024.110085

[6] Ponse K, Kleuker F, Fejér M, Serra-Gómez A, Plaat A, Moerland T. Reinforcement learning for sustainable energy: a survey. arXiv:2407.18597 [[preprint]]. 2024. https://doi.org/10.48550/arXiv.2407.18597

[7] Ur Rehman A. Reinforcement learning as a control layer for electric vehicle interaction with multi-energy systems: a comprehensive review. Renew Sustain Energy Rev 2026;231:116733. https://doi.org/10.1016/j.rser.2026.116733

[8] García J, Fernández F. A comprehensive survey on safe reinforcement learning. J Mach Learn Res 2015;16(42):1437–80. https://jmlr.org/papers/v16/garcia15a.html.

[9] Gu S, Yang L, Du Y, Chen G, Walter F, Wang J, et al. A review of safe reinforcement learning: methods, theories, and applications. IEEE Trans Pattern Anal Mach Intell 2024;46(12):11216–35. https://doi.org/10.1109/TPAMI.2024.3457538

[10] Ma Z, Jiang G, Hu Y, Chen J. A review of physics-informed machine learning for building energy modeling. Appl Energy 2025;381:125169. https://doi.org/10.1016/j.apenergy.2024.125169

[11] Banerjee C, Nguyen K, Fookes C, Raissi M. A survey on physics informed reinforcement learning: review and open problems. Expert Syst Appl 2025;287:128166. https://doi.org/10.1016/j.eswa.2025.128166

[12] Yu P, Zhang H, Song Y, Wang Z, Dong H, Ji L. Safe reinforcement learning for power system control: a review. Renew Sustain Energy Rev 2025;223:116022. https://doi.org/10.1016/j.rser.2025.116022

[13] Kumar R, De M. Advancement in power system resilience through deep reinforcement learning: a comprehensive review. Renew Sustain Energy Rev 2025;222:115951. https://doi.org/10.1016/j.rser.2025.115951

[14] Yan Z, Xu Y. A multi-agent deep reinforcement learning method for cooperative load frequency control of a multi-area power system. IEEE Trans Power Syst 2020;35(6):4599–608. https://doi.org/10.1109/TPWRS.2020.2999890

[15] Li J, Yu T. Deep reinforcement learning based multi-objective integrated automatic generation control for multiple continuous power disturbances. IEEE Access 2020;8:156839–50. https://doi.org/10.1109/ACCESS.2020.3019535

[16] Rozada S, Apostolopoulou D, Alonso E. Load frequency control: a deep multi-agent reinforcement learning approach. In: 2020 IEEE Power & Energy Society General Meeting (PESGM). IEEE; 2020. p. 1–5. https://doi.org/10.1109/PESGM41954.2020.9281614

[17] Xiao T, Chen Y, Diao H, Huang S, Shen C. Fast-converging deep reinforcement learning for optimal dispatch of large-scale power systems under transient security constraints. J Mod Power Syst Clean Energy 2025;13(5):1495–506. https://doi.org/10.35833/MPCE.2024.000624

[18] Hao G, Li Y, Li Y, Zheng J, Yao W, Jiang L, et al. Robust reinforcement learning-based resilient operation of networked microgrids. IEEE Trans Ind Appl 2026;62(2):3515–30. https://doi.org/10.1109/TIA.2025.3619015

[19] Tang Q, Guo H, Chen Q. Multi-market bidding behavior analysis of energy storage system based on inverse reinforcement learning. IEEE Trans Power Syst 2022;37(6):4819–31. https://doi.org/10.1109/TPWRS.2022.3150518

[20] Nutakki M, Mandava S, Koduru SS. Advanced load scheduling in HEMS with deep reinforcement learning. In: 2024 2nd international conference on cyber physical systems, power electronics and electric vehicles (ICPEEV). IEEE; 2024. p. 1–6. https://doi.org/10.1109/ICPEEV63032.2024.10932102

[21] Li H, Wan Z, He H. Real-time residential demand response. IEEE Trans Smart Grid 2020;11(5):4144–54. https://doi.org/10.1109/TSG.2020.2978061

[22] Shahinas E, King A, Atmojo UD. Safe reinforcement learning for ship energy management optimization with LLM-based reward shaping. In: 2025 IEEE 30th international conference on emerging technologies and factory automation (ETFA). IEEE; 2025. p. 1–4. https://doi.org/10.1109/ETFA65518.2025.11205530

[23] King A, Shahinas E, Atmojo UD, Vyatkin V. Exploring safe reinforcement learning using safety shields derived with system-theoretic process analysis: a case-study on a cruise ship hotel system. In: 2025 IEEE 30th international conference on emerging technologies and factory automation (ETFA). IEEE; 2025. p. 1–4. https://doi.org/10.1109/ETFA65518.2025.11205793

[24] Hao Q. Model-based reinforcement learning for distributed energy trading in data center microgrids. In: 2025 5th international conference on intelligent power and systems (ICIPS). IEEE; 2025. p. 239–42. https://doi.org/10.1109/ICIPS67876.2025.11331999

[25] Zhao H, Wan J, Li L. Data center microgrid energy management based on model-based reinforcement learning. In: 2022 4th international conference on frontiers technology of information and computer (ICFTIC). IEEE; 2022. p. 365–71. https://doi.org/10.1109/ICFTIC57696.2022.10075219

[26] Sun Y, Ding Z, Dehghanian P, Teng F. Learning-enabled adaptive power capping scheme for cloud data centers. IEEE Trans Smart Grid 2025;16(6):4755–67. https://doi.org/10.1109/TSG.2025.3598070

[27] Zhang L, Lin R, Xie L, Dai W, Su H. Event-triggered constrained optimal control for organic rankine cycle systems via safe reinforcement learning. IEEE Trans Neural Netw Learn Syst 2024;35(5):7126–37. https://doi.org/10.1109/TNNLS.2022.3213825

[28] Hou S, Fu A, Salazar Duque EM, Palensky P, Chen Q, Vergara PP. DistFlow safe reinforcement learning algorithm for voltage magnitude regulation in distribution networks. J Mod Power Syst Clean Energy 2025;13(1):300–11. https://doi.org/10.35833/MPCE.2024.000253

[29] Zhao X, Xu Q. Explicit reinforcement learning safety layer for computationally efficient inverter-based voltage regulation. In: 2023 American control conference (ACC). IEEE; 2023. p. 4501–6. https://doi.org/10.23919/ACC55779.2023.10156201

[30] Zhang C, Fan P, Ma R, Bu S, Wen Y. A multi-layer intelligent voltage control strategy for distribution networks with coordinated microgrids and vehicle-to-everything participation. In: 2026 IEEE green technologies conference (GreenTech). IEEE; 2026. p. 1–6. https://doi.org/10.1109/GreenTech68285.2026.11471576

[31] Tarle M, Larsson M, Ingeström G, Nordström L, Björkman M. Safe reinforcement learning to improve FACTS setpoint control in presence of model errors. IEEE Trans Ind Appl 2025;61(6):8887–96. https://doi.org/10.1109/TIA.2025.3569502

[32] Weber D, Lange J, Wallscheid O. Safe reinforcement learning-based control for a voltage source inverter operating in an unbalanced grid. In: 2025 IEEE Kiel PowerTech. IEEE; 2025. p. 1–6. https://doi.org/10.1109/PowerTech59965.2025.11180230

[33] Hossain R, Olowolaju J, Livani H. Graph-based multi-agent safe reinforcement learning for voltage control in distribution grids. In: 2024 IEEE Power & Energy Society General Meeting (PESGM). IEEE; 2024. p. 1–5. https://doi.org/10.1109/PESGM51994.2024.10688443

[34] Zhang Y, Wang P, Yu L, Li N, Qiu J. Decoupled volt/var control with safe reinforcement learning based on approximate Bayesian inference. IEEE Trans Sustain Energy 2025;16(2):797–811. https://doi.org/10.1109/TSTE.2024.3485060

[35] Li Y, Dou X, Quan X, Zhang K, Zhang X. Attention-enhanced multi-agent safe reinforcement learning for distributed Volt-VAR control. In: 2025 4th international conference on power systems and electrical technology (PSET). IEEE; 2025. p. 80–5. https://doi.org/10.1109/PSET66242.2025.11296630

[36] Feng J, Shi Y, Qu G, Low SH, Anandkumar A, Wierman A. Stability constrained reinforcement learning for decentralized real-time voltage control. IEEE Trans Control Netw Syst 2024;11(3):1370–81. https://doi.org/10.1109/TCNS.2023.3338240

[37] Zhu S, Chen F, Yuan H, Tian Y, Li S. Voltage optimization in active distribution networks based on reinforcement learning with a voltage safety layer. In: 2024 9th Asia conference on power and electrical engineering (ACPEE). IEEE; 2024. p. 1434–8. https://doi.org/10.1109/ACPEE60788.2024.10532354

[38] Shang R. Voltage control of distribution networks using two-timescale safe deep reinforcement learning. In: 2025 6th international conference on smart grid and energy engineering (SGEE). IEEE; 2025. p. 165–8. https://doi.org/10.1109/SGEE68429.2025.11385810

[39] Cui W, Li J, Zhang B. Decentralized safe reinforcement learning for voltage control. In: 2022 American control conference (ACC). IEEE; 2022. p. 3351. https://doi.org/10.23919/ACC53348.2022.9867766

[40] Allahmoradi S, Liang X. Multi-agent safe reinforcement learning based real-time volt/var optimization for modern distribution networks. In: 2024 IEEE Canadian conference on electrical and computer engineering (CCECE). IEEE; 2024. p. 68–73. https://doi.org/10.1109/CCECE59415.2024.10667299

[41] Hashemnezhad M, Aristidou P. Safe multi-agent reinforcement learning volt-var optimization in active distribution networks. In: 2025 IEEE PES innovative smart grid technologies conference Europe (ISGT Europe). IEEE; 2025. p. 1–5. https://doi.org/10.1109/ISGTEurope64741.2025.11305347

[42] Yan R, Xing Q, Xu Y. Multi-agent safe graph reinforcement learning for PV inverters-based real-time decentralized volt/var control in zoned distribution networks. IEEE Trans Smart Grid 2024;15(1):299–311. https://doi.org/10.1109/TSG.2023.3277087

[43] Liu H, Wu W, Wang Y. Bi-level off-policy reinforcement learning for two-timescale volt/var control in active distribution networks. IEEE Trans Power Syst 2023;38(1):385–95. https://doi.org/10.1109/TPWRS.2022.3168700

[44] Liu H, Wu W. Federated reinforcement learning for decentralized voltage control in distribution networks. IEEE Trans Smart Grid 2022;13(5):3840–3. https://doi.org/10.1109/TSG.2022.3169361

[45] Wang W, Yu N, Gao Y, Shi J. Safe off-policy deep reinforcement learning algorithm for Volt-VAR control in power distribution systems. IEEE Trans Smart Grid 2020;11(4):3008–18. https://doi.org/10.1109/TSG.2019.2962625

[46] Gao Y, Wang W, Yu N. Consensus multi-agent reinforcement learning for Volt-VAR control in power distribution networks. IEEE Trans Smart Grid 2021;12(4):3594–604. https://doi.org/10.1109/TSG.2021.3058996

[47] Sun X, Xu Z, Qiu J, Liu H, Wu H, Tao Y. Optimal volt/var control for unbalanced distribution networks with human-in-the-loop deep reinforcement learning. IEEE Trans Smart Grid 2024;15(3):2639–51. https://doi.org/10.1109/TSG.2023.3337843

[48] Guo G, Zhang M, Gong Y, Xu Q. Safe multi-agent deep reinforcement learning for real-time decentralized control of inverter based renewable energy resources considering communication delay. Appl Energy 2023;349:121648. https://doi.org/10.1016/j.apenergy.2023.121648

[49] Gao Y, Yu N. Model-augmented safe reinforcement learning for Volt-VAR control in power distribution networks. Appl Energy 2022;313:118762. https://doi.org/10.1016/j.apenergy.2022.118762

[50] Wang S, Duan J, Shi D, Xu C, Li H, Diao R, et al. A data-driven multi-agent autonomous voltage control framework using deep reinforcement learning. IEEE Trans Power Syst 2020;35(6):4644–54. https://doi.org/10.1109/TPWRS.2020.2990179

[51] Fan TH, Lee XY, Wang Y. PowerGym: a reinforcement learning environment for Volt-Var control in power distribution systems. In: Proceedings of the 4th annual learning for dynamics and control conference, vol. 168. PMLR; 2022. p. 21–33. https://proceedings.mlr.press/v168/fan22a.html.

[52] Chen G. Augmented Lagrangian-based safe reinforcement learning approach for distribution system volt/var control. arXiv:2410.15188 [preprint]. 2024. https://doi.org/10.48550/arXiv.2410.15188

[53] Du Y, Huang Q, Huang R, Yin T, Tan J, Yu W, et al. Physics-informed evolutionary strategy based control for mitigating delayed voltage recovery. IEEE Trans Power Syst 2022;37(5):3516–27. https://doi.org/10.1109/TPWRS.2021.3132328

[54] Dang Z, Han X, Niu Z, Wu C. Power system emergency control strategy based on dynamic spatio-temporal constrained graph reinforcement learning. In: 2025 international conference on applied electrical engineering and technology (AEET). IEEE; 2025. p. 12–17. https://doi.org/10.1109/AEET66561.2025.11307010

[55] Qiu J, Yang H, Zhang J, Gao J, Jiang T, Gao Q, et al. Parameter tuning of new type energy virtual synchronous generator based on physics-informed reinforcement learning. In: 2023 8th international conference on power and renewable energy (ICPRE). IEEE; 2023. p. 888–93. https://doi.org/10.1109/ICPRE59655.2023.10353614

[56] Gao J, Chen S, Li X, Zhang J. Transient voltage control based on physics-informed reinforcement learning. IEEE J Radio Freq Identif 2022;6:905–10. https://doi.org/10.1109/JRFID.2022.3213895

[57] Zhang H, Sun X, Lee MH, Moon J. Deep reinforcement learning-based active network management and emergency load-shedding control for power systems. IEEE Trans Smart Grid 2024;15(2):1423–37. https://doi.org/10.1109/TSG.2023.3302846

[58] Su T, Zhao J, Yao Y, Selim A, Ding F. Safe reinforcement learning-based transient stability control for islanded microgrids with topology reconfiguration. IEEE Trans Smart Grid 2025;16(4):3432–44. https://doi.org/10.1109/TSG.2025.3569696

[59] Zhang M, Xu Y, Sang L, Guo Y, Hatziargyriou ND. Virtual power plants for frequency regulation: a learning-based method with safety guarantee. IEEE Trans Smart Grid 2026;17(1):388–401. https://doi.org/10.1109/TSG.2025.3618896

[60] Bi C, Zhu L, Liu D, Lu C. A safe pre-decision making approach for power system voltage stability enhancement via safe deep reinforcement learning. In: 2024 IEEE Power & Energy Society General Meeting (PESGM). IEEE; 2024. p. 1–5. https://doi.org/10.1109/PESGM51994.2024.10688758

[61] Kwon KB, Mukherjee S, Vu TL, Zhu H. Risk-constrained reinforcement learning for inverter-dominated power system controls. IEEE Control Syst Lett 2023;7:3854–9. https://doi.org/10.1109/LCSYS.2023.3343948

[62] Zhao T, Wang J, Yue M. A barrier-certificated reinforcement learning approach for enhancing power system transient stability. IEEE Trans Power Syst 2023;38(6):5356–66. https://doi.org/10.1109/TPWRS.2022.3233770

[63] Wan X, Sun M, Chen B, Chu Z, Teng F. AdapSafe: adaptive and safe-certified deep reinforcement learning-based frequency control for carbon-neutral power systems. Proc AAAI Conf Artif Intell 2023;37(4):5294–302. https://doi.org/10.1609/aaai.v37i4.25660

[64] Cui W, Zhang B. Lyapunov-regularized reinforcement learning for power system transient stability. IEEE Control Syst Lett 2022;6:974–9. https://doi.org/10.1109/LCSYS.2021.3088068

[65] Yuan Z, Zhao C, Cortés J. Reinforcement learning for distributed transient frequency control with stability and safety guarantees. Syst Control Lett 2024;185:105753. https://doi.org/10.1016/j.sysconle.2024.105753

[66] Vu TL, Mukherjee S, Huang R, Huang Q. Barrier function-based safe reinforcement learning for emergency control of power systems. In: 2021 60th IEEE conference on decision and control (CDC). IEEE; 2021. p. 3652–7. https://doi.org/10.1109/CDC45484.2021.9683573

[67] Hossain RR, Yin T, Du Y, Huang R, Tan J, Yu W, et al. Efficient learning of power grid voltage control strategies via model-based deep reinforcement learning. Mach Learn 2024;113(5):2675–700. https://doi.org/10.1007/s10994-023-06422-w

[68] Xia Y, Xu Y, Wang Y, Mondal S, Dasgupta S, Gupta AK, et al. A safe policy learning-based method for decentralized and economic frequency control in

isolated networked-microgrid systems. IEEE Trans Sustain Energy 2022;13(4):1982–93. https://doi.org/10.1109/TSTE.2022.3178415

[69] Cui W, Jiang Y, Zhang B. Reinforcement learning for optimal primary frequency control: a Lyapunov approach. IEEE Trans Power Syst 2023;38(2):1676–88. https://doi.org/10.1109/TPWRS.2022.3176525

[70] Zhou Y, Zhou L, Shi D, Zhao X. Coordinated frequency control through safe reinforcement learning. In: 2022 IEEE Power & Energy Society General Meeting (PESGM). IEEE; 2022. p. 1–5. https://doi.org/10.1109/PESGM48719.2022.9916894

[71] Vu TL, Mukherjee S, Yin T, Huang R, Tan J, Huang Q. Safe reinforcement learning for emergency load shedding of power systems. In: 2021 IEEE Power & Energy Society General Meeting (PESGM). IEEE; 2021. p. 1–5. https://doi.org/10.1109/PESGM46819.2021.9638007

[72] Mittal A, Kumar I. Trust-aware safe reinforcement learning and graph neural surrogates for real-time power grid management. In: 2026 international conference on electronics and renewable systems (ICEARS). IEEE; 2026. p. 1080–5. https://doi.org/10.1109/ICEARS67481.2026.11416721

[73] Yang X, Lin C, Liu H, Wu W. RL2: reinforce large language model to assist safe reinforcement learning for energy management of active distribution networks. IEEE Trans Smart Grid 2025;16(4):3419–31. https://doi.org/10.1109/TSG.2025.3568226

[74] Hong L, Wu M, Gao Y, He J, Wang Y, Zhu J, et al. Dynamic distribution network reconfiguration considering V2G-enabled EV aggregation stations: a safe reinforcement learning approach. IEEE Trans Ind Appl 2026;62(3):4977–89. https://doi.org/10.1109/TIA.2025.3635584

[75] Yan D, Shi Z, Wang X, Gao Y, Pu T, Wang J. Efficient and stable learning for distribution network operation: a model-based reinforcement learning approach. CSEE J Power Energy Syst 2025;11(3):1080–92. https://doi.org/10.17775/CSEEJPES.2023.09100

[76] Guan Y, Ma W, Che L, Shahidehpour M. Model-based safe reinforcement learning for active distribution network scheduling. IEEE Trans Smart Grid 2025;16(3):2375–88. https://doi.org/10.1109/TSG.2025.3547843

[77] Eichelbeck M, Markgraf H, Althoff M. CommonPower: a framework for safe data-driven smart grid control. IEEE Trans Smart Grid 2026;17(1):71–82. https://doi.org/10.1109/TSG.2025.3616402

[78] Du S, Pu T, Dong L, Qiao J. Multi-agent safe reinforcement learning based distributed optimal dispatch for active distribution network with incomplete information. CSEE J Power Energy Syst 2025;1–11. Advance online publication. https://doi.org/10.17775/CSEEJPES.2023.06460

[79] Cui H, Ye Y, Hu J, Tang Y, Lin Z, Strbac G. Online preventive control for transmission overload relief using safe reinforcement learning with enhanced spatial-temporal awareness. IEEE Trans Power Syst 2024;39(1):517–32. https://doi.org/10.1109/TPWRS.2023.3257259

[80] Wu H, Dong Y, Ke J, Wang X, Jiang C, Liu J, et al. A safe reinforcement learning approach integrated with weather forecasting for real-time optimal operation of distribution networks. In: 2025 4th international conference on power systems and electrical technology (PSET). IEEE; 2025. p. 624–32. https://doi.org/10.1109/PSET66242.2025.11296586

[81] Hao G, Li Y, Li Y, Guang K, Zeng Z. Safe reinforcement learning for active distribution networks reconfiguration considering uncertainty. IEEE Trans Ind Appl 2025;61(1):1757–69. https://doi.org/10.1109/TIA.2024.3462663

[82] Kou P, Liang D, Wang C, Wu Z, Gao L. Safe deep reinforcement learning-based constrained optimal control scheme for active distribution networks. Appl Energy 2020;264:114772. https://doi.org/10.1016/j.apenergy.2020.114772

[83] Li H, He H. Learning to operate distribution networks with safe deep reinforcement learning. IEEE Trans Smart Grid 2022;13(3):1860–72. https://doi.org/10.1109/TSG.2022.3142961

[84] Weiss X, Mohammadi S, Khanna P, Hesamzadeh MR, Nordström L. Safe deep reinforcement learning for power system operation under scheduled unavailability. In: 2023 IEEE Power & Energy Society General Meeting (PESGM). IEEE; 2023. p. 1–5. https://doi.org/10.1109/PESGM52003.2023.10252619

[85] Wu T, Scaglione A, Arnold D. Constrained reinforcement learning for predictive control in real-time stochastic dynamic optimal power flow. IEEE Trans Power Syst 2024;39(3):5077–90. https://doi.org/10.1109/TPWRS.2023.3326121

[86] Zhang X, Ge S, Zhou Y, Liu H, Zhang S, Jiang C. Graph-based safe reinforcement learning for dynamic optimal power flow with hybrid action space considering time-varying network topologies. J Mod Power Syst Clean Energy 2026;14(1):250–60. https://doi.org/10.35833/MPCE.2024.001198

[87] Wu Z, Zhang M, Gao S, Wu ZG, Guan X. Physics-informed reinforcement learning for real-time optimal power flow with renewable energy resources. IEEE Trans Sustain Energy 2025;16(1):216–26. https://doi.org/10.1109/TSTE.2024.3452489

[88] Lei S, Wei R, Wang Y, Yan D, Wang X, Dai S. Power system optimal dispatch driven by intelligent operators based on safe reinforcement learning. In: 2025 international conference on new power system technology (PowerCon). IEEE; 2025. p. 1–5. https://doi.org/10.1109/PowerCon66300.2025.11294203

[89] Chen Y, Du Q, Liu H, Cheng L, Younis MS. Improved proximal policy optimization algorithm for sequential security-constrained optimal power flow based on expert knowledge and safety layer. J Mod Power Syst Clean Energy 2024;12(3):742–53. https://doi.org/10.35833/MPCE.2023.000232

[90] Wu Y, Ye Y, Hu J, Zhao P, Liu L, Strbac G, et al. Chance constrained MDP formulation and Bayesian advantage policy optimization for stochastic dynamic optimal power flow. IEEE Trans Power Syst 2024;39(5):6788–91. https://doi.org/10.1109/TPWRS.2024.3430650

[91] Yi Z, Wang X, Yang C, Yang C, Niu M, Yin W. Real-time sequential security-constrained optimal power flow: a hybrid knowledge-data-driven reinforcement learning approach. IEEE Trans Power Syst 2024;39(1):1664–80. https://doi.org/10.1109/TPWRS.2023.3262843

[92] Yan Z, Xu Y. A hybrid data-driven method for fast solution of security-constrained optimal power flow. IEEE Trans Power Syst 2022;37(6):4365–74. https://doi.org/10.1109/TPWRS.2022.3150023

[93] Wang X, Zhong H, Zhang G, Ruan G, He Y, Yu Z. Look-ahead AC optimal power flow: a model-informed reinforcement learning approach. In: 2023 IEEE 6th international electrical and energy conference (CIEEC). IEEE; 2023. p. 1382–7. https://doi.org/10.1109/CIEEC58067.2023.10165725

[94] Stanojev O, Mitridati L, de Nardis di Prata R, Hug G. Safe reinforcement learning for strategic bidding of virtual power plants in day-ahead markets. In: 2023 IEEE international conference on communications, control, and computing technologies for smart grids (SmartGridComm). IEEE; 2023. p. 1–7. https://doi.org/10.1109/SmartGridComm57358.2023.10333971

[95] Wolgast T, Nieße A. Approximating energy market clearing and bidding with model-based reinforcement learning. IEEE Access 2024;12:145106–17. https://doi.org/10.1109/ACCESS.2024.3472480

[96] Yi Z, Xu Y, Wu C. Model-free economic dispatch for virtual power plants: an adversarial safe reinforcement learning approach. IEEE Trans Power Syst 2024;39(2):3153–68. https://doi.org/10.1109/TPWRS.2023.3289334

[97] Wang Q, Zhang X, Xu Y, Yi Z, Xu D. A low-carbon economic dispatch method for power systems with carbon capture plants based on safe reinforcement learning. IEEE Trans Ind Inform 2024;20(8):10542–53. https://doi.org/10.1109/TII.2024.3396355

[98] Ma Q, Liu Z, Ye Y, Liu X. Network-constrained P2P trading: a safety-aware decentralized multi-agent reinforcement learning approach. IEEE Trans Smart Grid 2025;16(6):5573–88. https://doi.org/10.1109/TSG.2025.3589888

[99] Zhao C, Song M, Wang W, Gao C. Personalized dynamic operating envelope-based P2P energy trading: a novel multiagent safe reinforcement learning. IEEE Trans Smart Grid 2026;17(4):3248–61. https://doi.org/10.1109/TSG.2026.3660840

[100] Rokhforoz P, Montazeri M, Fink O. Safe multi-agent deep reinforcement learning for joint bidding and maintenance scheduling of generation units. Reliab Eng Syst Saf 2023;232:109081. https://doi.org/10.1016/j.ress.2022.109081

[101] Wang X, Ke J, Wu H, Dong Y, Jiang C, Huang W, et al. A robust safe reinforcement learning approach for power grid resilience enhancement against typhoons via DER flexibility aggregation. IEEE Trans Ind Appl 2026;62(2):3545–56. https://doi.org/10.1109/TIA.2025.3619007

[102] Wu M, Yang Q, Xu D, Fang R, Yang Y, Yang D. Resilience improvement strategy for the power-transportation coupled network based on safe reinforcement learning. In: 2025 6th international conference on power engineering (ICPE). IEEE; 2025. p. 423–8. https://doi.org/10.1109/ICPE68635.2025.11407922

[103] Du Y, Wu D. Deep reinforcement learning from demonstrations to assist service restoration in islanded microgrids. IEEE Trans Sustain Energy 2022;13(2):1062–72. https://doi.org/10.1109/TSTE.2022.3148236

[104] Gao Y, Wang W, Shi J, Yu N. Batch-constrained reinforcement learning for dynamic distribution network reconfiguration. IEEE Trans Smart Grid 2020;11(6):5357–69. https://doi.org/10.1109/TSG.2020.3005270

[105] Zhu Y. Power grid cascading failure mitigation by reinforcement learning. arXiv:2108.10424 [[preprint]]. 2021. https://doi.org/10.48550/arXiv.2108.10424

[106] She B, Li F, Cui H, Shuai H, Oboreh-Snapps O, Bo R, et al. Inverter PQ control with trajectory tracking capability for microgrids based on physics-informed reinforcement learning. IEEE Trans Smart Grid 2024;15(1):99–112. https://doi.org/10.1109/TSG.2023.3277330

[107] Hao G, Li Y, Li Y, Jiang L, Zeng Z. Lyapunov-based safe reinforcement learning for microgrid energy management. IEEE Trans Neural Netw Learn Syst 2025;36(6):9985–99. https://doi.org/10.1109/TNNLS.2024.3496932

[108] Eichelbeck M, Markgraf H, Althoff M. Contingency-constrained economic dispatch with safe reinforcement learning. In: 2022 21st IEEE international conference on machine learning and applications (ICMLA). IEEE; 2022. p. 597–602. https://doi.org/10.1109/ICMLA55696.2022.00103

[109] Hong SH, Lee HS. Robust energy management system with safe reinforcement learning using short-horizon forecasts. IEEE Trans Smart Grid 2023;14(3):2485–8. https://doi.org/10.1109/TSG.2023.3240588

[110] Li H, Wang Z, Li L, He H. Online microgrid energy management based on safe deep reinforcement learning. In: 2021 IEEE symposium series on computational intelligence (SSCI). IEEE; 2021. p. 1–8. https://doi.org/10.1109/SSCI50451.2021.9659545

[111] Jendoubi I, Bouffard F. Multi-agent hierarchical reinforcement learning for energy management. Appl Energy 2023;332:120500. https://doi.org/10.1016/j.apenergy.2022.120500

[112] Ye Y, Wang H, Chen P, Tang Y, Strbac G. Safe deep reinforcement learning for microgrid energy management in distribution networks with leveraged spatial–temporal perception. IEEE Trans Smart Grid 2023;14(5):3759–75. https://doi.org/10.1109/TSG.2023.3243170

[113] Li T, Pan A, Zhang Y, Wang X, Liu Z, Li J. An anti-fragile optimization approach for integrated energy system based on safe reinforcement learning. In: 2024 IEEE international conference on energy internet (ICEI). IEEE; 2024. p. 229–34. https://doi.org/10.1109/ICEI63732.2024.10917257

[114] Sayed AR, Zhang X, Wang G, Qiu J, Wang C. Online operational decision-making for integrated electric-gas systems with safe reinforcement learning. IEEE Trans Power Syst 2024;39(2):2893–906. https://doi.org/10.1109/TPWRS.2023.3320172

[115] Sun Q, Wang X, Liu Z, Lin W, He J, Pei W. Dynamic energy dispatch strategy for integrated energy system based on constrained reinforcement learning. CSEE J Power Energy Syst 2025;11(5):2413–26. https://doi.org/10.17775/CSEEJPES.2021.08770

[116] Li Y, Cheng Z, Li Y, Li X, Zhu S, Fan Y, et al. Model-based reinforcement learning requirements analysis for multi-energy complementary system. In: 2025 China automation congress (CAC). IEEE; 2025. p. 7359–63. https://doi.org/10.1109/CAC67268.2025.11486763

[117] Fan P, Ma R, Bu S, Ke S, Wen Y. Ensuring multi-microgrids emergency resilience and user-side demand via vehicle-to-X: a transfer hierarchical safe reinforcement learning. In: 2026 IEEE green technologies conference (GreenTech). IEEE; 2026. p. 1–6. https://doi.org/10.1109/GreenTech68285.2026.11471598

[118] Wang Y, Qiu D, Sun M, Strbac G, Gao Z. Secure energy management of multi-energy microgrid: a physical-informed safe reinforcement learning approach. Appl Energy 2023;335:120759. https://doi.org/10.1016/j.apenergy.2023.120759

[119] Ceusters G, Putratama MA, Franke R, Nowé A, Messagie M. An adaptive safety layer with hard constraints for safe reinforcement learning in multi-energy management systems. Sustain Energy Grids Netw 2023;36:101202. https://doi.org/10.1016/j.segan.2023.101202

[120] Qiu D, Dong Z, Zhang X, Wang Y, Strbac G. Safe reinforcement learning for real-time automatic control in a smart energy-hub. Appl Energy 2022;309:118403. https://doi.org/10.1016/j.apenergy.2021.118403

[121] Zhang Q, Dehghanpour K, Wang Z, Qiu F, Zhao D. Multi-agent safe policy learning for power management of networked microgrids. IEEE Trans Smart Grid 2021;12(2):1048–62. https://doi.org/10.1109/TSG.2020.3034827

[122] Li Y, He S, Li Y, Shi Y, Zeng Z. Federated multiagent deep reinforcement learning approach via physics-informed reward for multimicrogrid energy management. IEEE Trans Neural Netw Learn Syst 2024;35(5):5902–14. https://doi.org/10.1109/TNNLS.2022.3232630

[123] Hu Z, Chan KW, Zhu Z, Wei X, Zheng W, Bu S. Techno–economic modeling and safe operational optimization of multi-network constrained integrated community energy systems. Adv Appl Energy 2024;15:100183. https://doi.org/10.1016/j.adapen.2024.100183

[124] Niazi MA, Kumar V, Sajid Q, Koondhar MA, Kim YS, Mohd Zainuri MAA, et al. A physics-informed reinforcement learning approach to vehicle-to-grid control with real-time battery degradation. IEEE Access 2026;14:7879–94. https://doi.org/10.1109/ACCESS.2026.3652847

[125] Wang S, Lin J. Beyond profit: a multi-objective framework for electric vehicle charging station operations. In: 2024 IEEE 99th vehicular technology conference (VTC2024-spring). IEEE; 2024. p. 1–5. https://doi.org/10.1109/VTC2024-Spring62846.2024.10683552

[126] Li L, Xu L, Liu X, Wang L, Fei A. Hierarchical charging and computation scheduling for connected electric vehicles via safe reinforcement learning. In: IEEE INFOCOM 2024 - IEEE conference on computer communications workshops (INFOCOM WKSHPS). IEEE; 2024. p. 1–6. https://doi.org/10.1109/INFOCOMWKSHPS61880.2024.10620839

[127] Wu T, Scaglione A, Ravi N, Peisert S, Arnold D. Optimal control of differentially private EV charging: a scalable learning approach under uncertainty. IEEE Internet Things J 2025;12(24):55061–75. https://doi.org/10.1109/JIOT.2025.3622650

[128] Hossen MS, Ramasamy G, Sarker MT, Eng NE. Real-world tariff-aware safe reinforcement learning for grid-stable OCPP EV charging networks. IEEE Access 2026;14:18530–45. https://doi.org/10.1109/ACCESS.2026.3657040

[129] Zhang Y, Hu J, Min G, Chen X, Georgalas N. Joint charging scheduling and computation offloading in EV-assisted edge computing: a safe DRL approach. IEEE Trans Mob Comput 2024;23(9):8757–72. https://doi.org/10.1109/TMC.2024.3355868

[130] Revathi G, Arun SV, Athithya KC, Dharaneesh A. Forecasting-aided safe reinforcement learning for hybrid solar-grid EV charging with dual-battery optimization. In: 2025 5th international conference on evolutionary computing and mobile sustainable networks (ICECMSN). IEEE; 2025. p. 1925–30. https://doi.org/10.1109/ICECMSN68058.2025.11383507

[131] Fan J, Liebman A, Wang H. Safety-aware reinforcement learning for electric vehicle charging station management in distribution network. In: 2024 IEEE Power & Energy Society General Meeting (PESGM). IEEE; 2024. p. 1–5. https://doi.org/10.1109/PESGM51994.2024.10688856

[132] Hao L, Liu W, Huang Q, Jin J. Constrained policy learning for voltage control and peak power mitigation in EV fast charging stations. In: 2025 IEEE PES innovative smart grid technologies - Asia (ISGT Asia). IEEE; 2025. p. 48–53. https://doi.org/10.1109/ISGTAsia63446.2025.11431365

[133] Shi X, Xu Y, Chen G, Guo Y. An augmented Lagrangian-based safe reinforcement learning algorithm for carbon-oriented optimal scheduling of EV aggregators. IEEE Trans Smart Grid 2024;15(1):795–809. https://doi.org/10.1109/TSG.2023.3289211

[134] Lee S, Choi DH. Three-stage deep reinforcement learning for privacy-and safety-aware smart electric vehicle charging station scheduling and volt/var control. IEEE Internet Things J 2024;11(5):8578–89. https://doi.org/10.1109/JIOT.2023.3319588

[135] Li H, Wan Z, He H. Constrained EV charging scheduling based on safe deep reinforcement learning. IEEE Trans Smart Grid 2020;11(3):2427–39. https://doi.org/10.1109/TSG.2019.2955437

[136] Yang H, Xu Y, Guo Q. Dynamic incentive pricing on charging stations for real-time congestion management in distribution network: an adaptive model-based safe deep reinforcement learning method. IEEE Trans Sustain Energy 2024;15(2):1100–13. https://doi.org/10.1109/TSTE.2023.3327986

[137] Orfanoudakis S, Oliehoek FA, Palensky P, Vergara PP. Physics-informed reinforcement learning for large-scale EV smart charging considering distribution network voltage constraints. Appl Energy 2026;421:128224. https://doi.org/10.1016/j.apenergy.2026.128224

[138] Li F, Li M, Li S, Wu Y, Song Y, Li H. Rational-safe reinforcement learning energy management for hybrid electric vehicles. In: IECON 2025 – 51st annual conference of the IEEE industrial electronics society. IEEE; 2025. p. 1–6. https://doi.org/10.1109/IECON58223.2025.11221059

[139] Guo L, Ren X, Cao X, Liu R, Qin Y, Cao D. Safe reinforcement learning-based eco-driving control of autonomous HEV in off-road scenarios. IEEE Trans Transp Electrif 2026;12(2):2221–34. https://doi.org/10.1109/TTE.2025.3640938

[140] Biswas A, Acquarone M, Wang H, Miretti F, Misul DA, Emadi A. Safe reinforcement learning for energy management of electrified vehicle with novel physics-informed exploration strategy. IEEE Trans Transp Electrif 2024;10(4):9814–28. https://doi.org/10.1109/TTE.2024.3361462

[141] Lin Y, Chu L, Hu J, Zhang Y, Hou Z. An intelligent energy management strategy for plug-in hybrid electric vehicle inspired from Monte Carlo tree search. In: 2022 IEEE 25th international conference on intelligent transportation systems (ITSC). IEEE; 2022. p. 811–6. https://doi.org/10.1109/ITSC55140.2022.9921954

[142] Xu X, Zhang L, Lai J, Yang L, Xiao J. Safe reinforcement learning for power allocation of hybrid energy storage systems in electric vehicles using PPO and predictive safety filter. IEEE Trans Transp Electrif 2025;11(1):4024–34. https://doi.org/10.1109/TTE.2024.3450731

[143] Tao J, Xu Z, Ma L, Tian G, Wu C. Neural network and reinforcement learning based energy management strategy for Battery/Supercapacitor HEV. In: 2024 IEEE 19th conference on industrial electronics and applications (ICIEA). IEEE; 2024. p. 1–5. https://doi.org/10.1109/ICIEA61579.2024.10665301

[144] Rasic C, Favaro P, Wang Y, Toubeau JF. Safe reinforcement learning for battery energy storage participation in the imbalance settlement. IEEE Trans Energy Mark Policy Regul 2026;4(2):292–305. https://doi.org/10.1109/TEMPR.2025.3639758

[145] Stai E, Gotzias G, Papadostefanaki M, Papavassiliou S. Distributed constrained real-time control of multiple batteries in green networks. IEEE Netw Lett 2025;7(4):332–6. https://doi.org/10.1109/LNET.2025.3582414

[146] Hao Y, Lu Q, Wang X, Jiang B. Adaptive model-based reinforcement learning for fast-charging optimization of lithium-ion batteries. IEEE Trans Ind Inform 2024;20(1):127–37. https://doi.org/10.1109/TII.2023.3257299

[147] Locher L, Stai E, Hug G. A safe combined reinforcement learning and model predictive control scheme for utility-level battery control in distribution grids. IEEE Trans Smart Grid 2026;17(1):144–60. https://doi.org/10.1109/TSG.2025.3617966

[148] Jeon S, Nguyen HT, Choi DH. Safety-integrated online deep reinforcement learning for mobile energy storage system scheduling and volt/var control in power distribution networks. IEEE Access 2023;11:34440–55. https://doi.org/10.1109/ACCESS.2023.3264687

[149] Yuan M, Zou C. Lifelong reinforcement learning for health-aware fast charging of lithium-ion batteries. IEEE Trans Transp Electrif 2026;12(1):1129–40. https://doi.org/10.1109/TTE.2025.3625421

[150] Huo X, Liu B, Dong J, Lian J, Liu M. Optimal management of grid-interactive efficient buildings via safe reinforcement learning. In: IECON 2024 - 50th annual conference of the IEEE industrial electronics society. IEEE; 2024. p. 1–6. https://doi.org/10.1109/IECON55916.2024.10905618

[151] Bhole MK, Zope PH, Patil PJ. Simulation and optimization of HVAC systems using machine learning. In: 2025 2nd international conference on integration of computational intelligent system (ICICIS). IEEE; 2025. p. 1–5. https://doi.org/10.1109/ICICIS65613.2025.11371046

[152] Ding X, An Z, Rathee A, Du W. A safe and data-efficient model-based reinforcement learning system for HVAC control. IEEE Internet Things J 2025;12(7):8014–32. https://doi.org/10.1109/JIOT.2025.3540402

[153] Bhole MK, Zope PH, Patil PJ. Optimization of HVAC (heating ventilation and air conditioning systems) using machine learning. In: 2025 3rd international conference on intelligent cyber physical systems and internet of things (ICoICI). IEEE; 2025. p. 257–62. https://doi.org/10.1109/ICoICI65217.2025.11254495

[154] Yu P, Zhang H, Song Y. District cooling system control for providing regulation services based on safe reinforcement learning with barrier functions. Appl Energy 2023;347:121396. https://doi.org/10.1016/j.apenergy.2023.121396

[155] Yu P, Zhang H, Song Y, Hui H, Chen G. District cooling system control for providing operating reserve based on safe deep reinforcement learning. IEEE Trans Power Syst 2024;39(1):40–52. https://doi.org/10.1109/TPWRS.2023.3237888

[156] Markgraf H, Althoff M. Safe multi-agent reinforcement learning for price-based demand response. In: 2023 IEEE PES innovative smart grid technologies Europe (ISGT EUROPE). IEEE; 2023. p. 1–6. https://doi.org/10.1109/ISGTEUROPE56780.2023.10407281

[157] Hossain MB, Pokhrel SR, Choi J. Orchestrating smart grid demand response operations with URLLC and MuZero learning. IEEE Internet Things J 2024;11(4):6692–704. https://doi.org/10.1109/JIOT.2023.3314832

[158] Zhang J, Sang L, Xu Y, Sun H. Networked multiagent-based safe reinforcement learning for low-carbon demand management in distribution networks. IEEE Trans Sustain Energy 2024;15(3):1528–45. https://doi.org/10.1109/TSTE.2024.3355123

[159] Liu H, Liu Q, Rao C, Wang F, Alsokhiry F, Shvetsov AV, et al. An effective energy management layout-based reinforcement learning for household demand response in digital twin simulation. Sol Energy 2023;258:95–105. https://doi.org/10.1016/j.solener.2023.04.051

[160] Huang C, Zhang H, Wang L, Luo X, Song Y. Mixed deep reinforcement learning considering discrete-continuous hybrid action space for smart home energy management. J Mod Power Syst Clean Energy 2022;10(3):743–54. https://doi.org/10.35833/MPCE.2021.000394

[161] Xie J, Ajagekar A, You F. Multi-agent attention-based deep reinforcement learning for demand response in grid-responsive buildings. Appl Energy 2023;342:121162. https://doi.org/10.1016/j.apenergy.2023.121162

[162] Lesage-Landry A, Callaway DS. Batch reinforcement learning for network-safe demand response in unknown electric grids. Electr Power Syst Res 2022;212:108375. https://doi.org/10.1016/j.epsr.2022.108375

[163] Liang Z, Huang C, Su W, Duan N, Donde V, Wang B, et al. Safe reinforcement learning-based resilient proactive scheduling for a commercial building considering correlated demand response. IEEE Open Access J Power Energy 2021;8:85–96. https://doi.org/10.1109/OAJPE.2021.3064319

[164] Geidl M, Koeppel G, Favre-Perrod P, Klöckl B, Andersson G, Fröhlich K. Energy hubs for the future. IEEE Power Energy Mag 2007;5(1):24–30. https://doi.org/10.1109/MPAE.2007.264850

[165] Mohammadi M, Noorollahi Y, Mohammadi-Ivatloo B, Yousefi H. Energy hub: from a model to a concept—a review. Renew Sustain Energy Rev 2017;80:1512–27. https://doi.org/10.1016/j.rser.2017.07.030

[166] Zhang X, Shahidehpour M, Alabdulwahab A, Abusorrah A. Optimal expansion planning of energy hub with multiple energy infrastructures. IEEE Trans Smart Grid 2015;6(5):2302–11. https://doi.org/10.1109/TSG.2015.2390640

[167] Zheng Y, Li S, Tan R. Distributed model predictive control for on-connected microgrid power management. IEEE Trans Control Syst Technol 2018;26(3):1028–39. https://doi.org/10.1109/TCST.2017.2692739

[168] Wang Z, Chen B, Wang J, Begovic MM, Chen C. Coordinated energy management of networked microgrids in distribution systems. IEEE Trans Smart Grid 2015;6(1):45–53. https://doi.org/10.1109/TSG.2014.2329846

[169] Xu B, Oudalov A, Ulbig A, Andersson G, Kirschen DS. Modeling of lithium-ion battery degradation for cell life assessment. IEEE Trans Smart Grid 2018;9(2):1131–40. https://doi.org/10.1109/TSG.2016.2578950

[170] Duan J, Shi D, Diao R, Li H, Wang Z, Zhang B, et al. Deep-reinforcement-learning-based autonomous voltage control for power grid operations. IEEE Trans Power Syst 2020;35(1):814–7. https://doi.org/10.1109/TPWRS.2019.2941134

[171] Raissi M, Perdikaris P, Karniadakis GE. Physics-informed neural networks: a deep learning framework for solving forward and inverse problems involving nonlinear partial differential equations. J Comput Phys 2019;378:686–707. https://doi.org/10.1016/j.jcp.2018.10.045

[172] Huang B, Wang J. Applications of physics-informed neural networks in power systems - a review. IEEE Trans Power Syst 2023;38(1):572–88. https://doi.org/10.1109/TPWRS.2022.3162473

[173] Pham TH, De Magistris G, Tachibana R. OptLayer—Practical constrained optimization for deep reinforcement learning in the real world. In: 2018 IEEE international conference on robotics and automation (ICRA). IEEE; 2018. p. 6236–43. https://doi.org/10.1109/ICRA.2018.8460547

[174] Wabersich KP, Zeilinger MN. A predictive safety filter for learning-based control of constrained nonlinear dynamical systems. Automatica 2021;129:109597. https://doi.org/10.1016/j.automatica.2021.109597

[175] Marvi Z, Kiumarsi B. Safe reinforcement learning: a control barrier function optimization approach. Int J Robust Nonlinear Control 2021;31(6):1923–40. https://doi.org/10.1002/rnc.5132

[176] Chow Y, Nachum O, Duenez-Guzman E, Ghavamzadeh M. A Lyapunov-based approach to safe reinforcement learning. In: Advances in neural information processing systems, vol. 31. Curran Associates, Inc.; 2018. p. 8092–101. https://papers.nips.cc/paper/2018/hash/4fe5149039b52765bde64beb9f674940-Abstract.html.

[177] Han M, Zhang L, Wang J, Pan W. Actor-critic reinforcement learning for control with stability guarantee. IEEE Robot Autom Lett 2020;5(4):6217–24. https://doi.org/10.1109/LRA.2020.3011351

[178] Altman E. Constrained Markov decision processes. Chapman & Hall/CRC; 1999. https://doi.org/10.1201/9781315140223

[179] Paternain S, Calvo-Fullana M, Chamon LFO, Ribeiro A. Safe policies for reinforcement learning via primal-dual methods. IEEE Trans Autom Control 2023;68(3):1321–36. https://doi.org/10.1109/TAC.2022.3152724

[180] Liu Y, Ding J, Liu X. IPO: interior-point policy optimization under constraints. Proc AAAI Conf Artif Intell 2020;34(4):4940–7. https://doi.org/10.1609/aaai.v34i04.5932

[181] McMahan HB, Moore E, Ramage D, Hampson S, Agüera y Arcas B. Communication-efficient learning of deep networks from decentralized data. In: Proceedings of the 20th international conference on artificial intelligence and statistics, vol. 54. PMLR; 2017. p. 1273–82. https://proceedings.mlr.press/v54/mcmahan17a.html.

[182] Ray A, Achiam J, Amodei D. Benchmarking safe exploration in deep reinforcement learning. OpenAI; 2019. Technical report. https://openai.com/index/benchmarking-safe-exploration-in-deep-reinforcement-learning/.

[183] Prajna S, Jadbabaie A. Safety verification of hybrid systems using barrier certificates. In: Hybrid systems: computation and control, vol. 2993. Springer; 2004. p. 477–92. https://doi.org/10.1007/978-3-540-24743-2_32

[184] Ames AD, Coogan S, Egerstedt M, Notomista G, Sreenath K, Tabuada P. Control barrier functions: theory and applications. In: 2019 18th European control conference (ECC). IEEE; 2019. p. 3420–31. https://doi.org/10.23919/ECC.2019.8796030

[185] Hafner D, Lillicrap T, Ba J, Norouzi M. Dream to control: learning behaviors by latent imagination. In: International conference on learning representations; 2020. https://doi.org/10.48550/arXiv.1912.01603

[186] Chua K, Calandra R, McAllister R, Levine S. Deep reinforcement learning in a handful of trials using probabilistic dynamics models. In: Advances in neural information processing systems, vol. 31. Curran Associates, Inc.; 2018. p. 4754–65. https://doi.org/10.48550/arXiv.1805.12114